\pdfoutput=1
\documentclass[letterpaper,twocolumn,10pt]{article}
\usepackage{usenix-2020-09}
\usepackage{amsmath,amssymb,booktabs,array,graphicx,xcolor,multirow}
\usepackage{tikz}
\usetikzlibrary{positioning,arrows.meta,fit,shapes.geometric,backgrounds,calc}
\usepackage[font=small]{caption}
\usepackage{subcaption}

\hypersetup{hidelinks,pdfauthor={Yusheng Zheng, Yanpeng Hu, Tong Yu, Kexin Chu, Wei Zhang, Andi Quinn},pdftitle={ModelOS: Elevating Large Models to First-Class OS Abstractions}}
\newcommand{\sys}{ModelOS}
\title{\Large \bf \sys{}: Elevating Large Models to First-Class OS Abstractions}
\author{
{\rm Yusheng Zheng}$^{1}$\quad
{\rm Yanpeng Hu}$^{2}$\quad
{\rm Tong Yu}$^{3}$\quad
{\rm Kexin Chu}$^{4}$\quad
{\rm Wei Zhang}$^{4}$\quad
{\rm Andi Quinn}$^{1,5}$\\[4pt]
\normalsize
$^{1}$UC Santa Cruz\quad
$^{2}$ShanghaiTech University\quad
$^{3}$eunomia-bpf Community\quad
$^{4}$University of Connecticut\quad
$^{5}$Meta\\[4pt]
\normalsize\normalfont
\url{https://github.com/yunwei37/modelos}
}
\date{}

\begin{document}
\maketitle

\begin{abstract}
Dedicated GPU hosts run large model serving as their primary workload, demanding low latency execution alongside rapid loading, parking, and multiplexing of multi gigabyte models.
However, Linux and vendor GPU stacks add latency and interrupts, consume scarce GPU memory, delay cold starts and switches to tens of seconds, and stall multi model sharing beyond single GPU capacity.
These penalties arise because general purpose OS abstractions split model semantics in user space frameworks from hardware control in blind kernels and proprietary GPU runtimes, a boundary neither serving engines nor specialized CPU OSes cross.
We present \sys{}, a standalone Rust OS that replaces processes and static graphs with first-class model abstractions: Model Images, Model Instances, typed Model Objects, Steps, and Relocatable Canonical Programs.
\sys{} unites workload semantics with direct GPU and I/O ownership inside a reusable ring 0 substrate, turning Relocatable Canonical Programs into millisecond model context switches and collapsing scheduling and tiering into pluggable stateless Step Policies.
Against Linux serving engines and an identical 27B Model Image on Linux, \sys{} speeds up short requests 2.4$\times$ and oversubscribed sparse expert decoding 1.75$\times$ with zero interrupts, expands context 3.05$\times$, accelerates cold starts up to 73.4$\times$ and park wake cycles 12.5$\times$, and raises oversubscribed six model service target attainment 2.8--4.5$\times$.
\end{abstract}

\section{Introduction}
\label{sec:intro}

Dedicated GPU hosts run large language model (LLM) serving as their primary workload, including models whose weights and runtime state exceed a single GPU's video random access memory (VRAM).
Serving fleets operate dense transformers, hybrid recurrent attention models, and oversubscribed sparse Mixture of Experts (MoE) models under bursty and skewed multi model arrivals.
A dedicated AI host must therefore execute low latency inference steps while continuously loading, parking, waking, and multiplexing gigabyte scale models under strict targets for time to first token (TTFT) and time per output token (TPOT).

However, Linux and vendor GPU stacks impose steep penalties across steady state latency, usable GPU memory, lifecycle transitions, and multi model sharing.
In our characterization (\S\ref{sec:motivation}), OS networking, threading, and driver paths add milliseconds to short requests and fire tens of thousands of interrupts and translation lookaside buffer (TLB) shootdowns during long agent turns.
At the same time, per process CUDA contexts, driver arenas, and user space allocators consume over 2.5~GiB of scarce VRAM and sharply cap maximum context length.
Model startup and switching disrupt serving even more: cold starts and warm wakes across Checkpoint/Restore In Userspace (CRIU)~\cite{criu}, SGLang~\cite{zheng2024sglang}, ServerlessLLM~\cite{fu2024serverlessllm}, llama.cpp~\cite{llamacpp}, vLLM~\cite{kwon2023vllm}, and Strata~\cite{strata2026} stretch to tens of seconds or over ten minutes.
Multi model clusters must then choose between locking largely idle VRAM to avoid restarts or suffering frequent service level objective (SLO) violations whenever traffic shifts.

These penalties stem from a structural mismatch: dedicated AI hosts still run on general purpose OS abstractions (processes, anonymous virtual memory pages, files, sockets, and proprietary libcuda runtimes over ioctl driver interfaces) designed to isolate arbitrary programs.
This boundary splits resource management across two mutually blind layers.
The OS and GPU kernel driver own physical memory, GPU page tables, replayable page faults, access counters, copy engines, and storage queues, yet know nothing about model semantics.
User space frameworks understand tensors, key value (KV) blocks, prefix trees, and routed MoE experts, yet lack direct hardware control and act through process scoped libcuda contexts and address pinned static graphs.

Prior serving frameworks and specialized operating systems improve pieces of this stack without closing the split.
User space engines such as vLLM~\cite{kwon2023vllm} and SGLang~\cite{zheng2024sglang} add paged KV management, radix prefix caching, and sleep modes, yet sleep states stay inside single process CUDA contexts and static graphs require recapture or per step patching whenever layouts or batch shapes change.
Extensions such as ServerlessLLM~\cite{fu2024serverlessllm}, kvcached (Prism)~\cite{kvcached}, Aegaeon~\cite{aegaeon2025}, and Strata~\cite{strata2026} accelerate loading, KV sharing, or MoE offloading, yet still negotiate across process boundaries and opaque libcuda handles, forcing sprawling engine specific heuristics (\S\ref{sec:motivation}).
On the OS side, Exokernel~\cite{engler1995exokernel}, unikernels~\cite{kuenzer2021unikraft,raza2023ukl}, and kernel bypass dataplanes~\cite{peter2014arrakis,belay2014ix,zhang2021demikernel} lower CPU and I/O overhead, yet retain general purpose POSIX abstractions and leave discrete GPUs behind vendor drivers.

We argue that dedicated AI hosts should elevate large models to first-class OS abstractions inside ring 0, uniting workload semantics with direct hardware control.
This unification fits dedicated AI hosts because, unlike arbitrary programs with unpredictable control flow, a large model runs a fixed compute graph over verified compiled kernels while weights, prompts, and KV blocks stay passive data.
At load time, \sys{} verifies Model Image structure, compiled Executable and Linkable Format (ELF) operator digests, and memory layout inside a single trust domain, confining corrupted weights and untrusted prompts to numerical outputs while outer virtual machines isolate untrusted tenants (\S\ref{sec:safety}).

We present \sys{}, a standalone Rust operating system built around a reusable ring 0 kernel substrate and two core mechanisms.
First, \sys{} replaces processes and address pinned CUDA graphs with Model Images, Model Instances, and Relocatable Canonical Programs decoupled from fixed virtual addresses.
On park, the kernel tears down GPU page tables to reclaim VRAM while keeping compiled templates, so wake runs as a millisecond model context switch.
Second, \sys{} unifies VRAM, host RAM, and storage as typed Model Objects over direct GPU 2~MiB page tables, replayable page faults, access counters, independent copy engines, and polled network and NVMe queues, controlled by stateless Step Policies in 907 lines of Rust.

We evaluate \sys{} across dense, hybrid recurrent attention, and oversubscribed 512 expert MoE models against Linux engines and an identical 27B Model Image on Linux (\S\ref{sec:eval}).
On the identical 27B Model Image, explicit Linux allocation runs out of memory on 32~GiB while \sys{} lazily commits 21.66~GiB VRAM, cuts 48K prefill latency 11.7\% over Linux unified memory with zero interrupts or decode TLB shootdowns, and expands single GPU context 3.05$\times$.
Across steady state workloads, \sys{} speeds up short requests and dense batches 2.4$\times$, 20K agent decoding 1.85$\times$, and colocated 512 expert MoE decoding 1.75$\times$ over Strata, while protecting colocated chat latency 37.4$\times$ at 2.5\% batch cost.
Across lifecycle and multi model workloads, \sys{} speeds up cold starts 3.19--4.08$\times$ over CRIU and up to 73.4$\times$ over vLLM, accelerates 27B host RAM park wake round trips 12.5$\times$ over vLLM Sleep Level 1 (4.36$\times$ faster from cold NVMe vs Sleep Level 2), completes all 300/300 oversubscribed six model bursty requests (83.7\% SLO), and raises overload SLO attainment 2.8--4.5$\times$ over Sleep Level 2.

In summary, this paper makes three contributions:
\begin{itemize}
  \item \textbf{Workload characterization and model native OS abstractions (\S\ref{sec:motivation} and \S\ref{sec:abstractions}).} We quantify how process oriented OS and libcuda boundaries waste VRAM, stall lifecycle switches, and amplify page fault overhead across Azure, coding agent, and serving traces, and formulate five first-class abstractions (Model Images, Model Instances, Model Objects, Steps, and Relocatable Canonical Programs) that expose model semantics to ring 0.
  \item \textbf{Ring 0 model OS design (\S\ref{sec:design}).} We design a reusable ring 0 kernel substrate that decouples unmodified GPU operators from fixed virtual addresses for millisecond park and wake switches, while unifying VRAM, host RAM, and NVMe over direct 2~MiB GPU page tables, replayable page faults, copy engines, and polled I/O beneath stateless Step Policies.
  \item \textbf{Standalone Rust implementation and evaluation (\S\ref{sec:impl} and \S\ref{sec:eval}).} We build \sys{} across dense, hybrid recurrent attention, and oversubscribed 512 expert MoE models, and evaluate it against production Linux serving engines alongside a controlled same Model Image study isolating Linux and driver overheads.
\end{itemize}

\section{Background and Motivation}
\label{sec:motivation}

This section summarizes large model execution and discrete GPU hardware interfaces, then examines why running modern serving workloads on general purpose operating systems, proprietary user space libcuda runtimes, and ioctl based GPU kernel drivers incurs steep overheads across steady state latency, usable VRAM, lifecycle transitions, and multi model memory management.

\subsection{Large Model Execution and GPU Hardware}

LLM inference executes each request in two phases.
During prefill, the model processes input prompt tokens in parallel to populate per layer KV cache tensors and emit the first output token, which determines TTFT.
During decode, the model generates one token per step while reading prior KV tensors, which determines TPOT.
Multi Token Prediction (MTP)~\cite{gloeckle2024mtp} extends decode by drafting candidate future tokens and verifying them in a single forward pass.

Modern serving fleets run three architectural families with distinct memory behavior.
Dense transformers such as Qwen3-0.6B and Qwen3-8B~\cite{yang2025qwen3} activate every weight matrix on every token.
Hybrid recurrent attention models such as Qwen3.5-27B~\cite{qwen2026qwen35} combine Gated DeltaNet~\cite{yang2025gateddeltanet} linear recurrence layers with full attention layers, maintaining both fixed size recurrent state and growing KV cache blocks.
Sparse MoE models such as Qwen3.8-Flash-Next~\cite{qwen2026qwen38flash} route each token through a small subset of hundreds of expert feed forward networks whose total weights exceed single GPU VRAM, storing cold experts in host RAM or NVMe and either streaming active experts into VRAM or evaluating cold experts on CPU cores.
Across inference workloads, runtime state decomposes into typed memory objects: model weights, KV cache blocks, reusable prompt prefix snapshots, MoE expert slabs, and activation scratch buffers.

To serve these typed objects efficiently, discrete GPUs expose four hardware subsystems that govern latency and memory utilization:
(1)~the host submits compute kernels into Get/Put FIFO (GPFIFO) command rings and rings memory mapped doorbell registers,
(2)~dedicated hardware copy engines execute asynchronous direct memory access (DMA) transfers between host RAM and VRAM on independent runlists concurrently with streaming multiprocessors,
(3)~the GPU memory management unit (MMU) translates addresses through hierarchical page tables supporting 4~KiB, 64~KiB, and 2~MiB large pages, raises replayable page faults on unmapped accesses, and records hardware access counters per address range, and
(4)~device semaphores synchronize compute and copy queues directly in memory, and runlist priorities allow latency sensitive queues to preempt background work.

\subsection{Overhead of Process Centric OS and Driver Stacks}

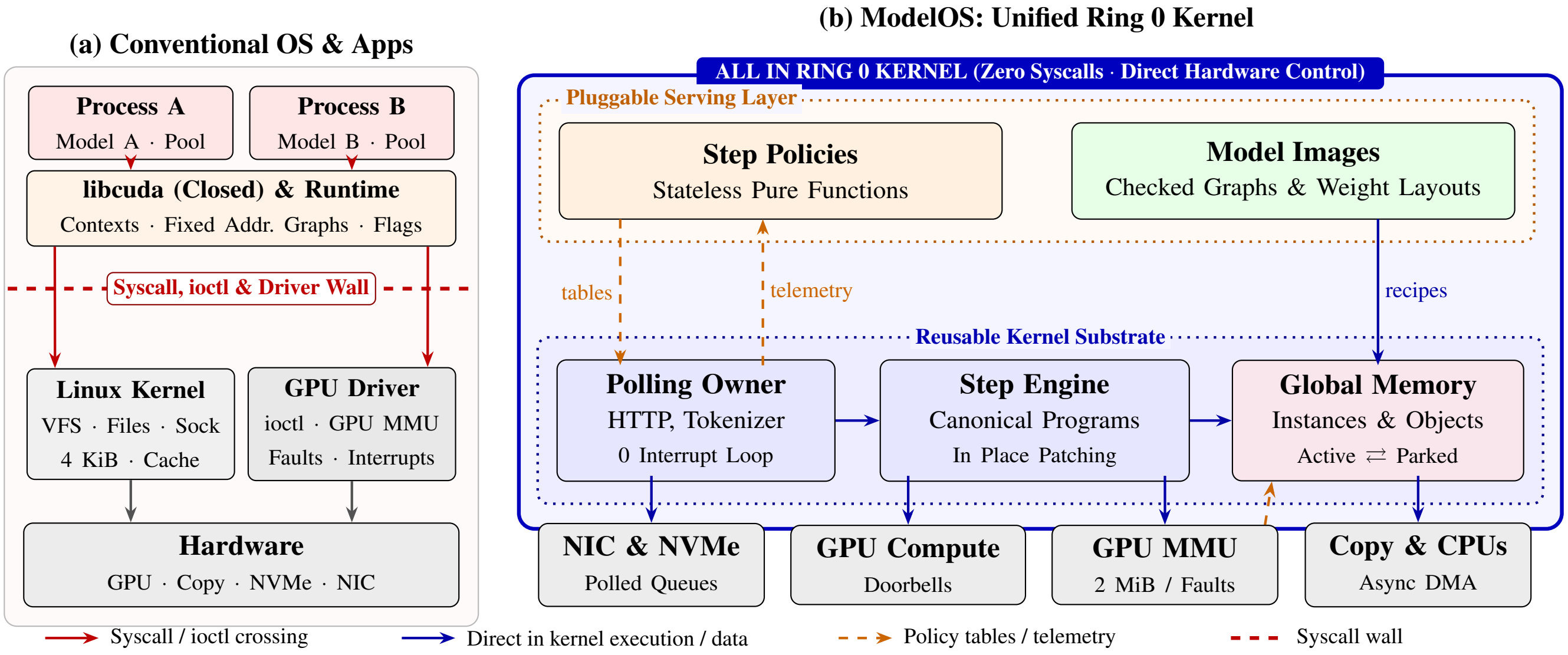
\begin{figure*}[t]
\centering
\begin{tikzpicture}[
  font=\small,
  lbox/.style={draw, rounded corners=3pt, align=center, inner sep=4.5pt, text width=4.65cm},
  topbox/.style={draw, rounded corners=3pt, align=center, inner sep=4.5pt, text width=4.65cm, minimum height=1.08cm},
  core/.style={draw, rounded corners=3pt, align=center, inner sep=4.5pt, minimum height=1.22cm},
  hw/.style={draw, rounded corners=3pt, align=center, inner sep=4pt, fill=gray!15, minimum height=0.88cm},
  data/.style={-{Stealth[length=5pt]}, thick, blue!65!black},
  ctrl/.style={-{Stealth[length=5pt]}, thick, orange!80!black, dashed},
  redarr/.style={-{Stealth[length=5pt]}, thick, red!75!black},
  wall/.style={draw=red!75!black, very thick, dashed},
  trust/.style={draw=green!50!black, very thick, dashed}
]
\node[font=\small\bfseries] at (2.70, 6.12) {(a) Conventional OS \& Apps};

\node[draw, rounded corners=2.5pt, align=center, inner sep=3pt, fill=red!10, text width=2.08cm, minimum height=0.82cm] (proca) at (1.46, 5.26) {%
  {\footnotesize\textbf{Process A}}\\
  {\scriptsize Model A $\cdot$ Pool}%
};
\node[draw, rounded corners=2.5pt, align=center, inner sep=3pt, fill=red!10, text width=2.08cm, minimum height=0.82cm] (procb) at (3.94, 5.26) {%
  {\footnotesize\textbf{Process B}}\\
  {\scriptsize Model B $\cdot$ Pool}%
};
\node[draw, rounded corners=2.5pt, align=center, inner sep=3pt, fill=orange!10, text width=4.60cm, minimum height=0.68cm] (libcuda) at (2.70, 4.30) {%
  {\footnotesize\textbf{libcuda (Closed) \& Runtime}}\\
  {\scriptsize Contexts $\cdot$ Fixed Addr. Graphs $\cdot$ Flags}%
};

\node[draw, rounded corners=2.5pt, align=center, inner sep=3.5pt, fill=gray!12, text width=2.08cm, minimum height=1.24cm] (linuxk) at (1.46, 1.88) {%
  {\footnotesize\textbf{Linux Kernel}}\\
  {\scriptsize VFS $\cdot$ Files $\cdot$ Sock}\\
  {\scriptsize 4~KiB $\cdot$ Cache}%
};
\node[draw, rounded corners=2.5pt, align=center, inner sep=3.5pt, fill=gray!18, text width=2.08cm, minimum height=1.24cm] (gpudrv) at (3.94, 1.88) {%
  {\footnotesize\textbf{GPU Driver}}\\
  {\scriptsize ioctl $\cdot$ GPU MMU}\\
  {\scriptsize Faults $\cdot$ Interrupts}%
};

\node[hw, text width=4.60cm] (lbot) at (2.70, 0.30) {%
  \textbf{Hardware}\\
  {\scriptsize GPU $\cdot$ Copy $\cdot$ NVMe $\cdot$ NIC}%
};

\begin{scope}[on background layer]
  \node[draw=gray!55, rounded corners=4pt, inner xsep=6pt, inner ysep=6pt, fit=(proca)(procb)(lbot), fill=red!2] (lpanel) {};
\end{scope}

\draw[redarr] (proca.south) -- (proca.south |- libcuda.north);
\draw[redarr] (procb.south) -- (procb.south |- libcuda.north);
\draw[redarr] ($(libcuda.south west)+(0.32,0)$) -- ($(linuxk.north west)+(0.32,0)$);
\draw[redarr] ($(libcuda.south east)+(-0.32,0)$) -- ($(gpudrv.north east)+(-0.32,0)$);
\draw[data, gray!65!black] (linuxk.south) -- (linuxk.south |- lbot.north);
\draw[data, gray!65!black] (gpudrv.south) -- (gpudrv.south |- lbot.north);

\draw[wall] (0.08, 3.40) -- (5.32, 3.40);
\node[fill=white, draw=red!55!black, rounded corners=2pt, inner sep=2pt, font=\scriptsize\bfseries, text=red!75!black] at (2.70, 3.40) {Syscall, ioctl \& Driver Wall};

\node[font=\small\bfseries] at (11.62, 6.42) {(b) \sys{}: Unified Ring 0 Kernel};

\node[topbox, fill=orange!12] (policy) at (8.75, 4.72) {%
  \textbf{Step Policies}\\
  {\footnotesize Stateless Pure Functions}%
};
\node[topbox, fill=green!10] (images) at (14.50, 4.72) {%
  \textbf{Model Images}\\
  {\footnotesize Checked Graphs \& Weight Layouts}%
};

\node[core, fill=blue!10, text width=2.80cm] (owner) at (7.80, 1.92) {%
  \textbf{Polling Owner}\\
  {\footnotesize HTTP, Tokenizer}\\
  {\scriptsize 0 Interrupt Loop}%
};
\node[core, fill=blue!10, text width=3.15cm] (step) at (11.60, 1.92) {%
  \textbf{Step Engine}\\
  {\footnotesize Canonical Programs}\\
  {\scriptsize In Place Patching}%
};
\node[core, fill=purple!10, text width=2.95cm] (mem) at (15.45, 1.92) {%
  \textbf{Global Memory}\\
  {\footnotesize Instances \& Objects}\\
  {\scriptsize Active $\rightleftarrows$ Parked}%
};

\begin{scope}[on background layer]
  \node[draw=blue!75!black, very thick, rounded corners=5pt, inner xsep=12pt, inner ysep=15pt, fit=(policy)(images)(owner)(step)(mem), fill=blue!4] (kernel) {};
  \node[fill=blue!75!black, text=white, rounded corners=2pt, font=\scriptsize\bfseries, inner xsep=6pt, inner ysep=2pt] at (kernel.north) {ALL IN RING 0 KERNEL (Zero Syscalls $\cdot$ Direct Hardware Control)};
  \node[draw=orange!70!black, dotted, thick, rounded corners=3.5pt, inner xsep=6pt, inner ysep=7pt, fit=(policy)(images), fill=orange!4] (upper) {};
  \node[font=\scriptsize\bfseries, text=orange!75!black, anchor=west, fill=blue!4, inner sep=1.5pt] at ($(upper.north west)+(0.25,0)$) {Pluggable Serving Layer};
  \node[draw=blue!55!black, dotted, thick, rounded corners=3.5pt, inner xsep=6pt, inner ysep=7pt, fit=(owner)(step)(mem), fill=blue!7] (lower) {};
  \node[font=\scriptsize\bfseries, text=blue!70!black, anchor=center, fill=blue!4, inner sep=1.5pt] at (lower.north) {Reusable Kernel Substrate};
\end{scope}

\node[hw, text width=2.25cm] (hw1) at (7.30, 0.30) {\textbf{NIC \& NVMe}\\{\scriptsize Polled Queues}};
\node[hw, text width=2.35cm] (hw2) at (10.18, 0.30) {\textbf{GPU Compute}\\{\scriptsize Doorbells}};
\node[hw, text width=2.25cm] (hw3) at (13.06, 0.30) {\textbf{GPU MMU}\\{\scriptsize 2~MiB / Faults}};
\node[hw, text width=2.25cm] (hw4) at (15.90, 0.30) {\textbf{Copy \& CPUs}\\{\scriptsize Async DMA}};

\draw[ctrl] (6.95, 4.18) -- node[left=1pt, font=\scriptsize, text=orange!80!black, fill=blue!4, inner sep=1pt]{tables} (6.95, 2.54);
\draw[ctrl] (8.55, 2.54) -- node[right=1pt, font=\scriptsize, text=orange!80!black, fill=blue!4, inner sep=1pt]{telemetry} (8.55, 4.18);
\draw[data] (15.45, 4.18) -- node[right=1pt, font=\scriptsize, text=blue!65!black, fill=blue!4, inner sep=1pt]{recipes} (15.45, 2.54);

\draw[data] (owner.east) -- (step.west);
\draw[data] (step.east) -- (mem.west);

\draw[data] (7.30, 1.30) -- (hw1.north);
\draw[data] (10.18, 1.30) -- (hw2.north);
\draw[data] (13.06, 1.30) -- (hw3.north);
\draw[data] (15.90, 1.30) -- (hw4.north);
\draw[ctrl] ($(hw3.north east)+(-0.15,0)$) -- ($(mem.south west)+(0.45,0)$);

\draw[redarr] (0.5, -0.52) -- (1.1, -0.52) node[right, text=black, font=\scriptsize]{Syscall / ioctl crossing};
\draw[data] (4.5, -0.52) -- (5.1, -0.52) node[right, text=black, font=\scriptsize]{Direct in kernel execution / data};
\draw[ctrl] (9.4, -0.52) -- (10.0, -0.52) node[right, text=black, font=\scriptsize]{Policy tables / telemetry};
\draw[wall] (13.8, -0.52) -- (14.4, -0.52) node[right, text=black, font=\scriptsize]{Syscall wall};
\end{tikzpicture}
\caption{Architectural contrast between conventional serving stacks and \sys{}. Panel~(a) shows how isolated processes, proprietary user space libcuda runtimes, Linux virtual file system (VFS) and page cache layers, and ioctl scoped GPU kernel drivers split model semantics from hardware control. Panel~(b) shows how \sys{} validates Model Images at load time and unifies a reusable ring 0 kernel substrate over direct GPU and I/O hardware under pluggable stateless Step Policies, turning model park and wake into fast Active and Parked transitions.}
\label{fig:arch}
\end{figure*}

When a single dense model runs exclusively on one GPU for hours, startup occurs once and one process owns all VRAM.
Modern interactive serving, long context agent turns, elastic multi model multiplexing, and oversubscribed MoE workloads break that assumption and expose three structural bottlenecks rooted in the split architecture illustrated in Figure~\ref{fig:arch}(a).

\paragraph{Steady state latency, interrupts, and VRAM consumption.}
Even when a model is already resident, general purpose OS networking, thread scheduling, and proprietary libcuda submission paths sit directly on the serving critical path.
Socket reads, tokenization threads, and driver submissions cross the user kernel boundary on every request, pushing a 64 input token Qwen3-0.6B turn to 5.48~ms in SGLang~\cite{zheng2024sglang}.
On the identical 27B weights and CUDA operators on Linux, explicit CUDA allocation runs out of memory (OOM) on 32~GiB, while NVIDIA Unified Virtual Memory (UVM) fires 43,215 interrupts, triggers roughly 1,000/s decode TLB shootdown inter processor interrupts (IPIs), and adds 795~ms to 48K prefill latency (\S\ref{sec:eval}).
Meanwhile, per process CUDA contexts, driver arenas, and caching allocators consume over 2.5~GiB of VRAM while uncontrolled OS page cache copies duplicate weights per process, leaving vLLM~\cite{kwon2023vllm} with at most 28.85~GiB usable VRAM and capping single request 27B context in SGLang at 15,760 tokens.

\paragraph{Heavyweight process lifecycle and static graphs.}
On Linux, each model server binds to an OS process and a heavyweight CUDA driver context holding private memory pools, driver modules, and CUDA graphs specialized for fixed shapes.
Every cold start or model switch traverses the virtual file system (VFS), the Linux page cache, pinned host staging buffers, GPU allocator initialization, and graph capture.
In our characterization (\S\ref{sec:eval}), cold starting even a 0.6B model takes 28.5--72.9~s across CRIU~\cite{criu}, SGLang, and ServerlessLLM~\cite{fu2024serverlessllm}.
At larger scales, Qwen3.5-27B cold start stretches to 36.2~s in llama.cpp~\cite{llamacpp} and 678.5~s in vLLM (including 38.5~s weight loading and 335 CUDA graphs consuming 180.4~MiB), while Qwen3.8-Flash-Next takes 31.8~s in Strata~\cite{strata2026} and 50.7~s in llama.cpp.
Native C++ engines still spend tens of seconds because captured command buffers embed fixed process virtual addresses, so parking a model or changing placement forces graph recapture or fragile user space graph caches.
Sleep modes such as vLLM Sleep Level 1 and Level 2 shorten restart inside one process, yet stay inside single process CUDA contexts that still pin 0.93~GiB of VRAM and 4.32--6.52~GB of host RAM even for Qwen3-0.6B and cannot share scratch arenas or KV slabs globally.

\paragraph{Split memory control and user space emulation.}
When multiple models contend for VRAM or when a sparse MoE model exceeds single GPU VRAM, conventional stacks fracture memory management across two mutually blind layers.
Linux and the vendor GPU kernel driver control physical RAM and VRAM frames, GPU page tables, 2~MiB mappings, hardware access counters, replayable page faults, and copy engine runlists, yet observe only anonymous pages, file descriptors, and opaque ioctl streams from proprietary libcuda.
\begin{figure}[t]
\centering
\includegraphics[width=\columnwidth]{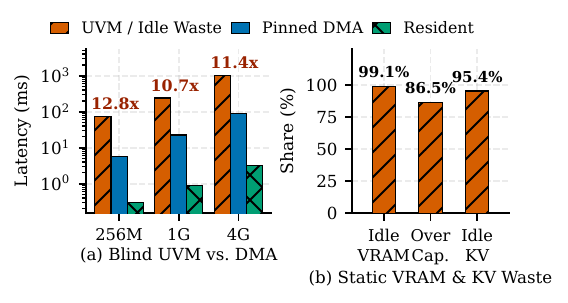}
\caption{Baseline characterization motivating \sys{}: (a)~Linux NVIDIA UVM fault migration versus pinned DMA and resident VRAM (10.7$\times$ to 12.8$\times$ penalty), and (b)~idle VRAM across 32 Azure Functions traces (99.1\%), coding agent sessions exceeding KV headroom (86.5\%), and idle agent KV time during tool gaps (95.4\%).}
\label{fig:motivation}
\end{figure}

When frameworks delegate page faults to NVIDIA UVM, migration stays blind to layer execution order, KV lifetimes, and MoE router outputs.
In our Linux measurement (Figure~\ref{fig:motivation}(a)), UVM fault migration takes 73.0--1,023.9~ms across 256~MiB to 4~GiB, running 10.7--12.8$\times$ slower than explicit pinned DMA (5.7--89.6~ms).
A single prefetch hint cuts 4~GiB migration to 94.1~ms, confirming that missing semantic knowledge rather than hardware bandwidth causes the gap.
Static per process VRAM reservation compounds this waste (Figure~\ref{fig:motivation}(b)): across 32 Azure Functions traces~\cite{zhang2021harvested} (1,331 invocations) replayed as models, fixed allocations sit idle 99.1\% of the time on average (91.4--99.99\%).
Similarly, across 393 anonymized production coding agent sessions (68,266 requests), 85.5\% of prompts exceed 32K tokens (p50 88.8K, p90 204.3K), 86.5\% of sessions exceed single GPU KV headroom, and 95.4\% of KV capacity time stays idle across inter turn tool gaps (p50 2.4~s, p90 107.0~s).
Conversely, user space engines understand every tensor, KV block, prefix tree node, and routed expert, yet lack direct control over GPU page tables, faults, or copy engine runlists, forcing complex user space emulation.
For instance, Strata 0.1.45 distributes MoE tiering across five source files governed by 760 environment flags alongside manual kernel patching and least recently used graph caches, while SGLang 0.5.23 maintains nine forward modes with fixed scheduler enumerations~\cite{strata2026,zheng2024sglang}.
Across processes, isolation turns global VRAM coordination into coarse interprocess communication or whole process teardown, leaving extensions such as ServerlessLLM, kvcached~\cite{kvcached}, and Aegaeon~\cite{aegaeon2025} bound by opaque driver handles and process scoped CUDA contexts.

\begin{table*}[t]
\centering
\caption{Qualitative comparison between \sys{} and representative OS, GPU system, and LLM serving families ($\checkmark$ full support, $\circ$ partial or scoped support, $\times$ unsupported).}
\label{tab:related_compare}
\footnotesize
\setlength{\tabcolsep}{4.5pt}
\begin{tabular}{@{} >{\raggedright\arraybackslash}p{6.55cm} c c c c c c @{}}
\toprule
\textbf{System Family \& Representative Works} & \textbf{\shortstack{Bypasses\\Linux/libcuda}} & \textbf{\shortstack{Direct GPU\\MMU \& DMA}} & \textbf{\shortstack{Relocatable\\Switch}} & \textbf{\shortstack{Global VRAM/\\RAM/NVMe}} & \textbf{\shortstack{Unmodified\\Kernels}} & \textbf{\shortstack{Pluggable\\Policies}} \\
\midrule
Specialized OSes \& dataplanes~\cite{engler1995exokernel,kuenzer2021unikraft,boos2020theseus,zhang2021demikernel,fried2024junction} & $\circ$ & $\times$ & $\times$ & $\times$ & $\times$ & $\checkmark$ \\
GPU OS \& driver extensions~\cite{rossbach2011ptask,fingler2023lake,coppock2025lithos,shen2025xsched,zheng2025gpuext} & $\times$ & $\circ$ & $\times$ & $\circ$ & $\checkmark$ & $\circ$ \\
GPU memory \& checkpoints~\cite{guo2024gmlake,prabhu2025vattention,zhang2026moonbright,wei2025phoenixos,park2022gpureplay} & $\circ$ & $\circ$ & $\circ$ & $\circ$ & $\checkmark$ & $\times$ \\
LLM serving \& elastic engines~\cite{kwon2023vllm,zheng2024sglang,fu2024serverlessllm,zhang2025blitzscale,aegaeon2025,strata2026} & $\times$ & $\times$ & $\circ$ & $\circ$ & $\checkmark$ & $\circ$ \\
Programmable \& persistent LLM~\cite{gim2025symphony,gim2025pie,cheng2026mpk} & $\times$ & $\times$ & $\times$ & $\times$ & $\circ$ & $\checkmark$ \\
\midrule
\textbf{\sys{} (this work)} & $\checkmark$ & $\checkmark$ & $\checkmark$ & $\checkmark$ & $\checkmark$ & $\checkmark$ \\
\bottomrule
\end{tabular}
\end{table*}

\subsection{Limitations of Prior OS Specialization}

Three established OS directions approach parts of this gap without resolving the GPU serving boundary (Table~\ref{tab:related_compare}).
Exokernel~\cite{engler1995exokernel} and library OS architectures expose raw hardware to untrusted libraries, yet target CPU, disk, and network multiplexing rather than GPU MMU and multi GiB tensor lifecycles.
Unikernels~\cite{madhavapeddy2013unikernels,kuenzer2021unikraft,raza2023ukl} link an application and kernel into one ring 0 image, yet retain threads, anonymous pages, and libcuda stacks blind to Model Objects.
GPU OS layers, driver hooks, and memory managers such as \texttt{gpu\_ext}~\cite{zheng2025gpuext}, LithOS~\cite{coppock2025lithos}, XSched~\cite{shen2025xsched}, vAttention~\cite{prabhu2025vattention}, MoonBright~\cite{zhang2026moonbright}, and PhoenixOS~\cite{wei2025phoenixos} improve GPU scheduling, virtual memory, or checkpointing inside Linux, yet still split Linux memory and scheduling from the GPU MMU while user space engines keep libcuda contexts and address pinned graphs behind ioctls.
Table~\ref{tab:paradigm} summarizes how \sys{} replaces each Linux primitive with a first-class model abstraction, whose design we detail next (\S\ref{sec:design}).

\begin{table}[t]
\centering
\caption{Comparison between process oriented Linux GPU stacks and first-class model native OS abstractions in \sys{}.}
\label{tab:paradigm}
\footnotesize
\setlength{\tabcolsep}{3.0pt}
\begin{tabular}{@{} >{\raggedright\arraybackslash}p{2.25cm} >{\raggedright\arraybackslash}p{2.70cm} >{\raggedright\arraybackslash}p{3.00cm} @{}}
\toprule
\textbf{Linux and GPU Stack} & \textbf{\sys{} Abstraction} & \textbf{Structural Advantage} \\
\midrule
Executable & \textbf{Model Image} & Checked at load and reused directly \\
Process and CUDA context & \textbf{Model Instance} & Shares global VRAM with fast park and wake \\
Static CUDA graphs & \textbf{Relocatable Canonical Programs} & Patches live addresses for 45.5--627~ms wake \\
Anonymous 4~KiB pages & \textbf{Model Objects} & Direct 2~MiB GPU MMU, faults, and DMA \\
Thread scheduler \& flags & \textbf{Steps \& Step Policies} & Pure functions writing global tables \\
\bottomrule
\end{tabular}
\end{table}

\section{Design}
\label{sec:design}

\sys{} is a model native operating system that replaces process oriented OS and driver stacks with reusable model abstractions while keeping serving policies and model declarations separate inside ring 0.
Four OS design goals derived from our motivation (\S\ref{sec:motivation}) govern its architecture:
\begin{itemize}
  \item \textbf{Goal 1 (Bare metal efficiency):} eliminate user kernel crossings, interrupt jitter, and per process runtime bloat to return nearly full GPU memory and near hardware latency to serving workloads.
  \item \textbf{Goal 2 (Elastic lifecycle and global multiplexing):} make model startup, parking, waking, and cross model sharing of VRAM, host RAM, and NVMe lightweight, globally coordinated OS operations rather than heavyweight processes or static reservations.
  \item \textbf{Goal 3 (Mechanism and policy separation):} expose reusable, model aware hardware mechanisms behind a narrow contract so diverse model architectures and serving heuristics evolve without modifying the kernel.
  \item \textbf{Goal 4 (Operator compatibility and explicit trust boundaries):} reuse unmodified production GPU kernels with no operator rewrites while enforcing load time Image checks, Rust kernel memory safety, per Instance GPU resource accounting, and hardware virtual machine isolation for untrusted multi tenancy.
\end{itemize}

These four goals create two direct design tensions: achieving ring 0 efficiency and millisecond model switching (Goals 1 and 2) without rewriting compiled CUDA operators or losing containment (Goal 4), and uniting semantic visibility with direct hardware control (Goal 2) without hardcoding serving heuristics into the OS (Goal 3).
Figure~\ref{fig:arch}(b) shows how \sys{} resolves both tensions through a two layer ring 0 architecture that separates declarative policies from hardware mechanisms.
The lower \emph{\sys{} kernel substrate} owns bare hardware directly and provides five first-class OS abstractions (\S\ref{sec:abstractions}), while the upper \emph{pluggable serving layer} supplies declarative Model Images and stateless Step Policies so engineers add new architectures or swap scheduling and tiering logic on the same substrate.
On request arrival, one dedicated lock free polling owner core parses and tokenizes the request, queries active Step Policies for admission and placement tables, binds a Relocatable Canonical Program to live Model Objects, submits directly to the GPU, and streams tokens back while compute runs asynchronously on the GPU and dedicated CPU workers.

\subsection{First-Class Model Native OS Abstractions}
\label{sec:abstractions}

To expose model semantics to the kernel substrate without tying the OS to any single serving engine, \sys{} replaces executables, processes, anonymous virtual memory pages, static graphs, and thread schedulers with five reusable abstractions.
A \emph{Model Image} is an immutable offline packaged bundle carrying unmodified production operator kernels (e.g., cuBLAS, SGLang, vLLM, and Strata binaries), compute graph recipes, weight layouts, and tokenizer metadata, satisfying Goal 4 with no custom kernel rewrites and adding new model families declaratively (Goal 3).
A \emph{Model Instance} represents a loaded Model Image whose residency state, bound programs, and assigned workers update as \sys{} transitions it between Active and Parked states (Goal 2).
A \emph{Model Object} is a typed memory unit, such as a weight tensor, KV block, prefix snapshot, MoE expert slab, or program buffer, with an explicit physical location across VRAM, host RAM, and NVMe extents (Goal 2).
A \emph{Step} is one execution round structured as a hardware dependency graph spanning GPU launches, CPU worker slices, asynchronous DMA transfers, and network frames (Goals 1 and 3).
Finally, a \emph{Relocatable Canonical Program} (\S\ref{sec:reloc}) decouples compiled GPU command streams from fixed virtual addresses so the Step engine patches live tensor and KV addresses in place across Steps and switches (Goals 2 and 4).

Inference \emph{Requests} advance through Steps under one unified progress frontier spanning prefill, decode, prefix reuse, and speculative decoding (the same Step interface also extends to fine tuning Jobs, \S\ref{sec:impl}).
Together, these five abstractions expose Model Object types, residency states, and execution dependencies to the kernel's resource managers while serving as a reusable foundation for serving systems.

\subsection{Relocatable Canonical Programs and Model Context Switches}
\label{sec:reloc}

Although these abstractions make model state visible to the kernel, achieving millisecond lifecycle switching without rewriting CUDA operators requires breaking the coupling between compiled GPU command streams and fixed virtual addresses.
User space engines spend tens to hundreds of seconds on cold start and switching because they pair process creation with CUDA graph capture pinned to fixed virtual addresses, embedded KV block pointers, and static batch geometry; virtual memory remapping alone still leaves graphs inside process scoped CUDA contexts.
\sys{} resolves this tension between Goal 2 and Goal 4 by unifying inference rounds and model transitions on one relocatable execution path.

An offline packager lowers each GPU launch sequence (either from a declarative graph or an offline captured engine trace) into a small discrete set of Relocatable Canonical Programs indexed by batch geometry, and live batches pad or chunk onto the next cached geometry.
Rather than embedding fixed virtual addresses into command buffers, each program separates immutable compiled operator encodings from live physical bindings across two relocatable artifacts: operator launch descriptors and the GPU command stream itself.
Typed relocation records identify every address field (kernel arguments, completion signals, copy targets, and device semaphores) and split into static per slot entries patched once on residency change and dynamic per Step entries patched during steady state execution.
Dynamic request parameters (token IDs, positions, sequence lengths, and KV block indices) live strictly in relocatable parameter tables uploaded via a single patched DMA copy rather than command constants.
Consequently, one cached program serves every batch matching its geometry, and double buffered preparation stages Step $N{+}1$ while Step $N$ executes on the GPU (\S\ref{sec:impl}).

Because compiled programs no longer depend on transient memory placement, \sys{} executes model transitions as native OS context switches.
To park an Active Model Instance, the kernel tears down its GPU page table mappings to reclaim VRAM immediately while retaining host RAM weights (when mirrored) and compiled Relocatable Canonical Programs.
To wake a Parked Model Instance, the kernel executes an ordinary Step composed of polled storage reads, pipelined multi engine DMA transfers, and GPU page table updates through the same scheduling and completion path used for token generation, preserving compiled programs across Active and Parked switches (Goal 2).

\subsection{Unified Global Memory and Direct Hardware Control}
\label{sec:memtiers}

Relocatable execution removes graph capture and restart bottlenecks, yet multi model sharing and oversubscribed MoE serving still stall when physical memory control remains split between a semantically blind OS and hardware blind user space engines.
\sys{} therefore consolidates all physical VRAM, host RAM, and NVMe extents across all Active and Parked Model Instances under one global memory manager.
Because the kernel substrate owns the GPU MMU and device queues directly in ring 0, model aware placement and scheduling drive ten hardware mechanisms without driver ioctls or interrupts (Goal 1).
At the GPU MMU, \sys{} uses 2~MiB large pages to shrink weight and KV TLB footprint, replayable page faults to demand place KV extents on first touch, hardware access counters to track KV and expert heat, and direct Model Image physical mappings.
Across execution and I/O queues, it drives direct GPU doorbells, independent copy engines for compute overlapped DMA, device semaphores, runlist priorities for latency sensitive preemption, polled NVMe queues for direct storage reads, and low power CPU address waits on completion words.

To match distinct tensor lifetimes without blind page fault thrashing, \sys{} exposes two complementary hardware memory pipelines to the global memory manager (\S\ref{sec:impl}).
First, for append only KV tail blocks, the fault handler provides zero-copy first touch placement: when a Step writes into an unmapped KV tail extent, it allocates a 2~MiB VRAM frame from admission reserves or reclaimed idle prefix snapshots, updates the page table, flushes the GPU TLB, and replays the fault in one batch.
Attention masks restrict reads to written token positions across prefill, decode, and speculative steps, and our single trust domain (\S\ref{sec:safety}) avoids cross tenant confidentiality leaks across recycled frames, so no initialization DMA is needed.
Second, for hot and cold tiering across VRAM, host RAM, and NVMe, hardware GPU access counters provide fine-grained object heat telemetry.
Between Steps, policies use this telemetry to rank idle Model Instances for parking and to trigger asynchronous copy engine migration paired with atomic GPU page table remapping.
This direct ownership of physical memory and Model Object semantics eliminates cross layer staging copies and enables elastic cross model VRAM sharing (Goals 1 and 2).

\subsection{Mechanism Policy Separation via Step Policies}
\label{sec:policies}

Direct hardware control provides fast mechanisms, but embedding scheduling and tiering heuristics directly inside the kernel would violate Goal 3 and repeat the fragility of user space LLM servers that entangle policy flags with driver workarounds.
\sys{} therefore enforces a strict separation between substrate mechanisms and serving policies.
Between Steps, the polling owner invokes pluggable Step Policies implemented as stateless pure functions over a narrow typed policy application binary interface (ABI).
Each policy reads a read-only snapshot of global hardware and workload telemetry (queue depths, request deadlines, VRAM headroom, access counters, and MoE router outputs) and emits compact declarative decision tables across five planes: residency (active, wake, park targets), admission (deadline ordering and KV leases), step budgets (prefill, decode, and MTP draft rows), tiering (hot VRAM promotion and cold RAM retention), and runlist priorities.
Substrate mechanisms execute those tables directly, making policies lock free, offline testable, and hot swappable without touching kernel code.

Two tier scheduling coordinates global multi model contention and per Step execution through this single contract.
Residency scheduling manages Model Instance placement and global VRAM reservations across models, holding pending wake placements while weights stage in host RAM.
Step budget scheduling allocates per Step token row budgets across prefill chunks, decode tokens, and speculative drafts, ordering urgent deadlines ahead of static phase preferences.
Because the Step engine, Relocatable Canonical Programs, and global memory manager stay architecture agnostic, dense transformers, hybrid recurrent attention models with speculative decoding, and oversubscribed sparse MoE models with hybrid CPU and GPU expert execution all run on the identical kernel substrate without custom kernel paths.

\subsection{Safety, Isolation, and Deployment Trust Model}
\label{sec:safety}

Because \sys{} places the kernel substrate and Step Policies inside ring 0, it must define clear fault containment and tenant boundaries.
\sys{} runs serving logic and unmodified GPU operators in ring 0 within a single trust domain per dedicated AI host (analogous to Singularity~\cite{hunt2007singularity} and Unikraft~\cite{kuenzer2021unikraft}), where an operator deploys verified Model Images and signed Step Policies.
Unlike arbitrary programs, model serving executes a fixed compute graph over verified GPU kernels while weights, KV blocks, and prompts remain passive data, letting \sys{} enforce Goal 4 through three explicit boundaries.

First, load time verification checks Model Image structure, operator digests, relocation tables, and declared tensor extents over verified GPU binaries and signed policy objects.
This fixes host control flow and host buffer bounds, while memory safe Rust and a pointer free typed policy ABI eliminate host pointer bugs across serving interfaces.
Second, direct GPU page table ownership enforces per Instance resource boundaries via disjoint GPU virtual address ranges, VRAM and host RAM ledger quotas, credit bounded queue submission, deterministic mapping teardown on park or release, and hardware fault trapping.
Third, for mutually untrusted cloud tenants, \sys{} boots natively inside lightweight Kernel Virtual Machine (KVM) guests with Virtual Function I/O (VFIO) and input output memory management unit (IOMMU) passthrough, providing hardware isolated GPU and memory domains.

\section{Implementation}
\label{sec:impl}

\sys{} maps the two layer design of \S\ref{sec:design} onto a standalone ring 0 Rust kernel booting on bare x86-64 hardware or inside a KVM guest with VFIO GPU passthrough.
Minimal early boot code handles the x86 boot header, decompression, E820 memory map discovery, Advanced Configuration and Power Interface (ACPI) table parsing, and worker core startup.
One dedicated Rust owner core then assumes direct control of all devices in a single lock free polling loop over four hardware interfaces:
(1)~network interface card (NIC) rings running an in kernel TCP stack, HTTP and Server Sent Events (SSE) server, and tokenizer;
(2)~polled NVMe queues streaming weight and prefix extents directly into physical memory;
(3)~GPU GPFIFO command rings, completion words, replayable page fault buffers, and access counter buffers; and
(4)~lockless descriptor rings dispatching vectorized CPU MoE expert kernels and copy assisted prompt workers to dedicated worker cores.
Because Step submission is non blocking, GPU compute executes asynchronously while the owner advances HTTP framing, tokenization, NVMe queues, and worker dispatch.
When all queues are quiet, cores sleep on completion or descriptor state words using hardware \texttt{UMWAIT} and \texttt{MWAIT} instructions, achieving 0 delivered hardware interrupts across active serving windows.

To control discrete GPUs directly from this polling loop without libcuda, \sys{} captures GPU initialization once offline per board and firmware version into a cyclic redundancy check (CRC32) verified boot tape.
At boot, the kernel replays PCI and register memory mapped I/O (MMIO) writes, VRAM initialization, boost clock setup, and live GPU System Processor (GSP) firmware remote procedure calls (RPCs), live patching timer offsets and inspecting channel allocation RPCs to discover instance blocks and handles.
Unlike GPUReplay~\cite{park2022gpureplay}, which replays register and memory traces of fixed mobile GPU workloads, the \sys{} boot tape initializes the GPU during kernel startup. Unrecoverable GPU faults require a virtual machine reset rather than in place device recovery.
After enabling interleaved runlist scheduling and compute preemption, the kernel manages five level 57 bit 2~MiB GPU page tables directly, uploads compiled CUDA binaries into segmented VRAM base address register (BAR) mappings, rings GPFIFO doorbells, and drives independent copy engines and device semaphores.

The two hardware memory pipelines of \S\ref{sec:memtiers} enforce strict progress and quiescence inside the owner loop.
On KV tail writes, the replayable page fault handler drains up to 64 fault entries per pass, allocates 2~MiB VRAM frames from admission reserves or reclaimed idle prefix snapshots, updates page table leaves, flushes the TLB, and posts one batched hardware fault replay.
Before reclaiming or migrating frames during parking or access counter tiering (1~s decaying heat score), the owner drains the Model Instance's active Step completion fence and pauses counter notifications.
This quiescence guarantees that no active compute or DMA reads stale backing across the five phase alias remap: allocate destination, map alias, issue asynchronous DMA, atomically swap page table entries with TLB invalidation, and remove the alias.

Atop these direct hardware queues, both declarative graph composition and offline captured engine graphs lower into one \texttt{ProgramTemplate} format with two relocatable binary structures.
The first is a descriptor arena of 256 byte aligned constant banks (\texttt{CB0}) paired with 384 byte GPU Queue Meta Data (QMD) descriptors.
Inside these descriptors, the kernel patches completion signals, dependent QMD chain pointers, constant bank pointers, worker publish flags, and 8 byte kernel argument pointers, tracking dirty byte ranges to skip uploading unchanged descriptors.
The second structure is a GPFIFO pushbuffer in which the kernel patches root launch commands, virtual copy engine packets, and device semaphore acquires and releases.
Load time checks verify every static and dynamic relocation site targets a declared Model Object extent, and double buffered preparation slots stage Step $N{+}1$ during Step $N$ while uploading dynamic request row tables in one patched DMA copy.
To keep serving policies extensible without rebuilding the kernel, standalone Step Policies compile against our typed policy ABI crate and hot load as dynamic ELF policy objects between Steps (for extensibility, a separate training controller module also implements host unit tested fine tuning steps over the same interface).

We integrate three production model families on this substrate: dense transformers (Qwen3-0.6B, Qwen3-8B), hybrid recurrent attention (Qwen3.5-27B in 4 bit floating point (NVFP4) with Gated DeltaNet, full attention, retained prefill index tables, and MTP), and oversubscribed sparse MoE (Qwen3.8-Flash-Next with 512 experts, resident VRAM expert caching, shared activation quantization buffers, asynchronous DMA staging, and polling CPU workers).
The complete OS totals 67,328 lines of Rust compiling to a 4.27~MiB \texttt{.text} image: 49,722 lines (73.9\%) for the kernel substrate and drivers, 16,699 lines (24.8\%) for all three model family bindings plus the shared activation and Linux adapter (\S\ref{sec:eval}), and 907 lines (1.3\%) for pluggable Step Policies.
AI coding agents assisted with implementation under human architectural design and verification.

\section{Evaluation}
\label{sec:eval}

We evaluate our four design goals (\S\ref{sec:design}) across four questions: cold start and park/wake speed (RQ1), oversubscribed multi model serving (RQ2), kernel GPU mechanisms and Step Policies (RQ3), and steady state efficiency, same Model Image Linux attribution, and footprint (RQ4).

\paragraph{Experimental setup and correctness.}
All experiments run on x86-64 hosts (24 core Intel Core Ultra 9 285K, Crucial T710 2~TB PCIe Gen5 NVMe SSD, 32~GiB NVIDIA GeForce RTX~5090; 128~GiB primary host for main serving runs and 64~GiB lab host for mechanism ablations, tool gap, and colocation runs) using KVM VFIO passthrough (QEMU 10.0.13, Linux 7.3, CUDA 13.0) inside an identical 32~GiB virtual machine (VM) with four dedicated CPU cores.
We evaluate Qwen3.5-27B (NVFP4 with MTP), bfloat16 (BF16) Qwen3-0.6B, Qwen3-8B, and Qwen3Guard 8B~\cite{zhao2025qwen3guard}, and oversubscribed 512 expert Qwen3.8-Flash-Next (3 bit quantized \texttt{IQ3\_S}, 83.6~GB) across cold starts, park/wake switches, multi turn \texttt{SWE-smith}~\cite{yang2025swesmith} coding agent sessions, six model (6M) oversubscribed traces, 178 request bursts, ShareGPT~\cite{sharegpt} conversational prompts, short end-to-end (E2E) requests, and colocation.
One compiled HTTP/SSE client drives \sys{} alongside vLLM 0.30/0.32~\cite{kwon2023vllm}, SGLang 0.5.23~\cite{zheng2024sglang}, Strata 0.1.45~\cite{strata2026}, llama.cpp~\cite{llamacpp}, CRIU 4.2.1~\cite{criu}, kvcached (Prism)~\cite{kvcached}, ServerlessLLM (SLLM)~\cite{fu2024serverlessllm}, LithOS~\cite{coppock2025lithos}, XSched~\cite{shen2025xsched}, fixed placement \sys{}, and our four mode same Model Image Linux adapter.
Correctness checks cover 1,093 Rust unit tests (page tables, relocation, KV eviction, and Gated DeltaNet (GDN) state), zero token mismatch on cold starts, bit identical output token IDs on the 48K same Model Image run, and coherent text or code verification across multi model and agent traces.

\subsection{Model Context Switches and Cold Start (RQ1)}

\begin{figure}[t]
\centering
\includegraphics[width=\columnwidth]{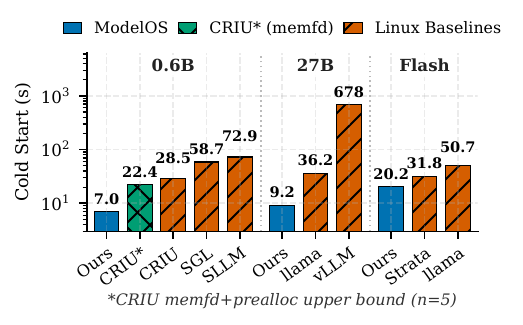}
\caption{Cold start from VM launch to first token (log scale) across 0.6B (including CRIU memfd upper bound), 27B, and Flash.}
\label{fig:rq1_cold}
\end{figure}

\begin{figure}[t]
\centering
\includegraphics[width=\columnwidth]{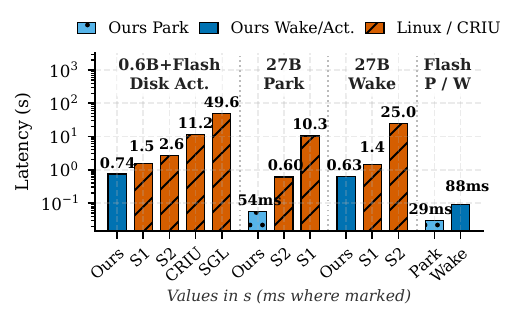}
\caption{0.6B disk activation beside a resident Flash instance (vs CRIU and vLLM Sleep), 27B park/wake, and Flash park/wake (log scale).}
\label{fig:rq1_switch}
\end{figure}

To answer RQ1, we first test whether direct ring 0 boot and polled NVMe streaming remove the multi second cold start barrier across three model scales under empty page caches (Figure~\ref{fig:rq1_cold}).
On Qwen3-0.6B ($n{=}5$ per system), \sys{} reaches first token in 7.00~s from VM launch (3.33~s from kernel resume; 7.48--7.85~s across seven later repeats), beating disk CRIU 4.2.1 by 4.08$\times$, memory backed \texttt{memfd} preallocated CRIU by 3.19$\times$, SGLang by 8.38$\times$, and native SLLM by 10.4$\times$.
Because fixed VM and GPU firmware initialization dominates \sys{} boot, scaling weights 45$\times$ to Qwen3.5-27B adds only 2.24~s (9.24~s total, 5.88~s resume), beating llama.cpp by 3.92$\times$ and cold vLLM by 73.4$\times$ (where cold compilation and 335 CUDA graphs dominate beyond 38.5~s of weight loading).
Even on 83.6~GB Qwen3.8-Flash-Next, \sys{} reaches first token in 20.24~s (16.51~s resume), 1.57$\times$ faster than Strata and 2.51$\times$ faster than llama.cpp.
These results show that bypassing Linux boot, VFS, and graph capture collapses per model startup to raw NVMe streaming plus one fixed firmware bring up.

Cold start runs once per host boot, whereas elastic multi model serving depends on fast park and wake switching once a host is running.
We therefore measure cold NVMe activation of 0.6B beside a resident Flash instance and host RAM park/wake cycles across 0.6B, 27B, and Flash (Figure~\ref{fig:rq1_switch}).
On 0.6B beside Flash ($n{=}5$), \sys{} activates from disk in 731--750~ms (284~ms alone), 2.0$\times$ faster than vLLM Sleep Level 1, 3.5$\times$ faster than Sleep Level 2, 15.0--15.4$\times$ faster than CRIU, and 66$\times$ faster than fresh SGLang, while warm host RAM cycles park in 63--68~ms (46$\times$ faster than SLLM at 3.02~s) and wake in 45.5~ms.
On 27B, keeping 19.6~GiB of weights mirrored in host RAM lets \sys{} park via page table teardown in 53.9--63.0~ms (163.9$\times$ faster than same tier vLLM Sleep Level 1 at 10.32~s and 11.2$\times$ faster than Sleep Level 2) and wake in 627~ms ready / 0.92~s first token, cutting the host RAM park wake round trip 12.5$\times$ over Sleep Level 1 (0.98 vs 12.27~s measured).
When host RAM cannot mirror weights, \sys{} still resumes 27B from cold NVMe in 5.81~s (4.30$\times$ faster ready / 4.36$\times$ faster first token than Sleep Level 2 at 24.96 / 25.36~s), while host RAM wake beats Sleep Level 2 by 39.8$\times$ to ready (27.6$\times$ to first token).
On Flash, \sys{} parks in 29.4~ms and wakes in 88.1~ms (7.2~ms DMA restoring the dense non expert spine and program state while cold experts stream on demand), whereas CRIU and Strata lack subsecond park/wake primitives.
Relocatable Canonical Programs thus turn multi gigabyte switches into millisecond page table and DMA operations.

Next, we test whether millisecond parking reclaims idle agent VRAM across real tool pauses (where 95.4\% of KV time sits idle, Figure~\ref{fig:motivation}(b)) on multi turn \texttt{SWE-smith} sessions (5K to 9K tokens, 8~s pause).
\sys{} parks 27B in 68.5~ms (copying only the incremental KV tail and GDN state while tearing down page tables), freeing 27.34~GiB VRAM (0.19~GiB held) while preserving 7,709 prefix tokens in host RAM.
Wake restores weights and KV in 1.0~s: waking ahead of turn 2 yields 320--480~ms TTFT (matching resident 514--564~ms and running 2.67--2.87$\times$ faster on paired sessions than 918--1,282~ms recomputation), while an unpredicted wake trades the 1.0~s reload for freeing 27.34~GiB across the pause.

\subsection{Global Multi Model Serving (RQ2)}

\begin{figure}[t]
\centering
\includegraphics[width=\columnwidth]{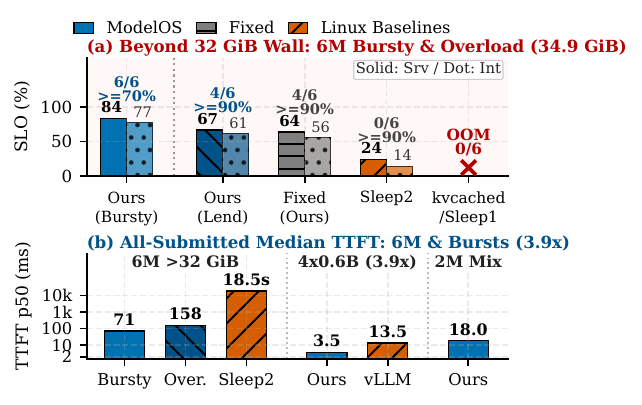}
\caption{Global multi model serving on one 32~GiB GPU: (a)~oversubscribed 6M (34.9~GiB $>$ 32~GiB) bursty ($N{=}300$, 6/6 models served) and continuous overload ($N{=}1{,}800$) SLO attainment, and (b)~all submitted median TTFT across 6M and 178 request bursts.}
\label{fig:rq2_slo}
\end{figure}

\begin{table*}[t]
\centering
\footnotesize
\renewcommand{\arraystretch}{0.88}
\setlength{\tabcolsep}{2.8pt}
\caption{Multi model serving on one 32~GiB RTX~5090 across oversubscribed 6M traces (34.9~GiB $>$ 32~GiB: 180~s staggered bursty and 600~s continuous overload) and 178 request bursts (server SLO: 2~s TTFT / 100~ms TPOT; interactive SLO: 500~ms / 30~ms; all submitted requests enter both SLO denominators and TTFT p50 with timeouts counted at 120~s).}
\label{tab:rq2_matrix}
\begin{tabular}{@{}llrrrrrrl@{}}
\toprule
\textbf{Workload} & \textbf{System} & \textbf{Done / $N$} & \textbf{Srv\%} & \textbf{Int\%} & \textbf{Per Model Srv\%} & \textbf{TTFT p50} & \textbf{TPOT} & \textbf{Outcome / Bottleneck} \\
\midrule
6M Bursty & \sys{} (Lending) & \textbf{300 / 300} & \textbf{83.7} & \textbf{77.3} & \textbf{70--90 (6/6)} & \textbf{71.0~ms} & 15.0~ms & 6/6 done (both 8B 30/30, 70\%) \\
6M Overload & \sys{} (Lending) & 1,346 / 1,800 & \textbf{66.9} & \textbf{61.3} & 99--100 (4), 0--3 (2) & \textbf{158.4~ms} & 19.3~ms & 4$\times$0.6B isolated + 150 8B done \\
6M Overload & \sys{} (Fixed) & 1,169 / 1,800 & 63.9 & 55.7 & 95--97 (4), 0 (2) & 188.7~ms & 16.9~ms & Static starves both 8B (0/600) \\
6M Overload & vLLM Sleep2 & 1,800 / 1,800 & 23.9 & 13.7 & 17--38 (0/6) & 18.5~s & 10.2~ms & 18~min init; all 6 collapse \\
6M (Both) & kvcached / Sleep1 & 0 / 300--1,800 & OOM & OOM & 0 (0/6) & n/a & n/a & CUDA / guest RAM OOM \\
\midrule
4$\times$0.6B Burst & \sys{} (Act / Park) & \textbf{178 / 178} & \textbf{100.0} & \textbf{99.4--100} & \textbf{100 (4/4)} & \textbf{3.5--3.7~ms} & 1.8~ms & 3.6--3.9$\times$ vs vLLM (54.7~ms park) \\
4$\times$0.6B Burst & vLLM (4 procs) & 178 / 178 & 100.0 & 100.0 & 100 (4/4) & 13.5~ms & 1.6~ms & 26~GiB VRAM, 416 thr., park fails \\
0.6B+8B Mix & \sys{} (Global) & \textbf{178 / 178} & \textbf{100.0} & \textbf{100.0} & \textbf{100 (2/2)} & \textbf{18.0--22.8~ms} & 3.9~ms & 4/4 repeats zero drops \\
\bottomrule
\end{tabular}
\end{table*}

Millisecond model switching alone cannot sustain SLOs when concurrent models exceed single GPU capacity; we next evaluate global ring 0 memory coordination on oversubscribed multi model workloads (RQ2, Table~\ref{tab:rq2_matrix} and Figure~\ref{fig:rq2_slo}).
The 6M workload combines four 0.6B models plus Qwen3-8B and Qwen3Guard 8B (34.9~GiB total weights $>$ 32~GiB VRAM, 120~s timeout) under both staggered bursts (180~s, $N{=}300$, matching Figure~\ref{fig:motivation}(b)) and worst case continuous overload (600~s, $N{=}1{,}800$, 3.0~req/s where both 8B models total 30.5~GiB and collide every second).
All submitted requests enter both SLO denominators (server: 2~s TTFT / 100~ms TPOT, MLPerf Llama 3.1 8B tier~\cite{reddi2020mlperf,mlperf2025llama31}; interactive: 500~ms / 30~ms) and reported median TTFT, counting timeouts at 120~s so survivor bias cannot inflate latency ratios.

Three findings emerge from Table~\ref{tab:rq2_matrix} and Figure~\ref{fig:rq2_slo}.
First, beyond 32~GiB, static process pools fail immediately: kvcached hits CUDA OOM on the sixth model (125~MiB free) and vLLM Sleep Level 1 exhausts both 32~GiB VRAM and 32~GiB guest RAM, while \sys{} pages cold Model Objects from NVMe.
Second, global VRAM lending separates bursty oversubscription from continuous overload gracefully.
Under staggered 6M bursts (four 0.6B models running continuously while both 8B models alternate 20~s bursts with 10~s gaps), \sys{} completes all 300/300 requests across all six models (both 8B models reach 70\% server SLO at 88--119~ms TTFT), confirming that millisecond switching multiplexes oversubscribed fleets cleanly when bursts stagger.
Under continuous 6M overload, vLLM Sleep Level 2 requires an 18~min init and completes all 1,800 requests, yet collapses all six models to 23.9\% server SLO and 18.5~s median TTFT (21.1~s on 0.6B, 12.5~s on 8B).
Fixed placement in \sys{} protects the four 0.6B models (1,200/1,800 requests) but starves both 8B models completely (0/600).
By contrast, global VRAM lending isolates all four 0.6B models at 99.3--100\% server SLO (135.1~ms median TTFT) and lends spare VRAM to finish 150 8B requests (+15.1\% total completions, 2.8--4.5$\times$ higher SLO and 117$\times$ lower all submitted median TTFT than Sleep Level 2, while transparently bounding the remaining 450/600 colliding 8B requests via timeout rather than collapsing the whole GPU).
Third, on within capacity 178 request bursts, \sys{} serves four 0.6B instances 3.6--3.9$\times$ faster than four process vLLM (without vLLM's 26.0~GiB static VRAM lock, 416 threads, or broken parked mode) and holds 100\% SLO across four mixed 0.6B+8B repeats, confirming Goals 2 and 3.

\subsection{Hardware Mechanisms, Colocation, and Policies (RQ3)}

\begin{figure}[t]
\centering
\includegraphics[width=\columnwidth]{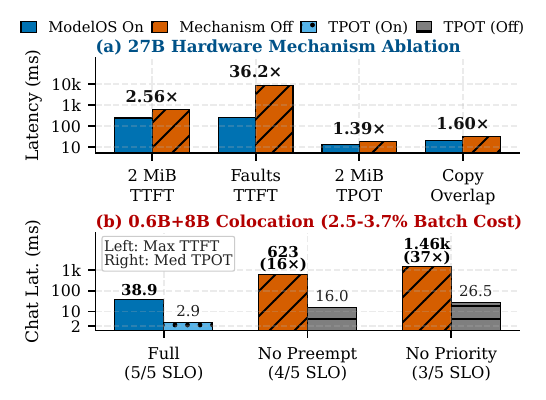}
\caption{Kernel GPU mechanisms (log scale): (a)~27B hardware mechanism ablations (2~MiB pages, replayable page faults, async copy overlap), and (b)~0.6B chat tail latency beside a 16 request 8B \texttt{SWE-smith} batch.}
\label{fig:rq3_mech}
\end{figure}

\begin{figure}[t]
\centering
\includegraphics[width=\columnwidth]{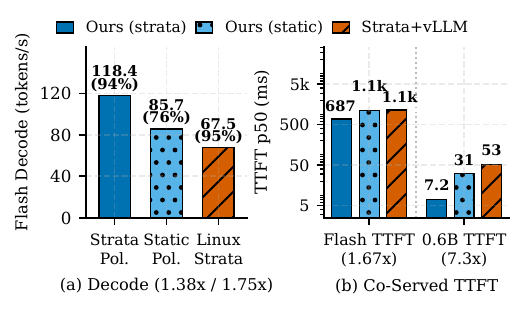}
\caption{Oversubscribed 512 expert Qwen3.8-Flash-Next + 0.6B colocated serving: swapping Step Policy (\texttt{static} to \texttt{strata}) on the unchanged kernel vs Linux Strata + vLLM across (a)~Flash decode throughput (GPU hit rate in parentheses) and (b)~colocated TTFT.}
\label{fig:rq3_moe}
\end{figure}

To isolate how much each ring 0 hardware mechanism and stateless Step Policy contributes to these gains (RQ3), we toggle GPU mechanisms one at a time on identical 27B weights, operators, and prompts (Figure~\ref{fig:rq3_mech}(a)).
2~MiB GPU pages outperform 4~KiB pages by 2.56$\times$ on 27B TTFT and 1.39$\times$ on TPOT (and cut 20K agent TTFT 1.25$\times$ on primary and 1.56$\times$ on lab), proving large page TLB reach directly speeds up attention and weight streaming.
Demand 2~MiB replayable page faults match premapped VRAM within +2.4~ms (247.0 vs 244.6~ms) while avoiding the 8,936~ms cost of eagerly committing and mapping the full virtual KV arena before first token (36.2$\times$ speedup), whereas Linux UVM demand faults trail pinned DMA 10.7--12.8$\times$.
Independent copy engine runlists overlap general matrix multiply (GEMM) with DMA by 1.60$\times$ in microbenchmarks, and hardware access counters add only 0.40--0.63\% decode overhead on 27B, making continuous residency telemetry practically free.

Next, we test whether ring 0 runlist priority and compute preemption isolate interactive latency when an interactive 0.6B chat stream ($n{=}5$) shares one 32~GiB GPU with a heavy 16 request 8B \texttt{SWE-smith} batch (Figure~\ref{fig:rq3_mech}(b)).
User space interposition baselines fail to run on this Blackwell (\texttt{sm\_120}, CUDA 13.0) stack: LithOS~\cite{coppock2025lithos} \texttt{libsmctrl} rejects all texture processing cluster (TPC) masks, and XSched~\cite{shen2025xsched} faults in \texttt{cuLaunchKernel} during vLLM graph capture.
Inside \sys{}, all 5/5 chat and 16/16 batch requests finish in every configuration, and enabling both priority and preemption meets 5/5 strict interactive SLOs (7.9~ms median / 38.9~ms max chat TTFT, 31.9~tokens/s batch throughput).
Without priority, max chat TTFT inflates 37.4$\times$ (median 4.3$\times$, strict SLO drops to 3/5) for only 2.5\% batch gain; without preemption, max TTFT inflates 16.0$\times$ (4/5 SLO) for 3.7\% batch gain, confirming low cost latency isolation.

\paragraph{Pluggable stateless Step Policies.}
To verify Goal 3, we measure both the call overhead of external ELF Step Policies and the end-to-end impact of hot swapping policies on an unchanged kernel.
On the 285K host ($n{=}100$ loads, $n{=}10{,}000$ calls), opening the 907 line default Step Policy ELF object takes 1.39~$\mu$s (27.2~$\mu$s init), and per step hooks take 14--240~ns across 4 routes, 32 queued requests, and 64 placement slots (3.41~$\mu$s for 48 layer $\times$ 128 slot MoE expert joining, $<$0.04\% of a decode step).
In Figure~\ref{fig:rq3_moe}, swapping only the Qwen3.8-Flash-Next placement policy from \texttt{static} to \texttt{strata} on the unchanged kernel raises GPU expert hit rate from 76.4\% to 94.3\% (3,572 tier promotions), speeding up Flash TTFT 1.64$\times$ and decode 1.38$\times$.
This higher GPU hit rate frees the four shared CPU cores from expert fallback, cutting colocated 0.6B TTFT 4.3$\times$ (31.1 to 7.2~ms) and proving complex MoE tiering reduces to a swappable stateless policy.

\subsection{Efficiency, Linux Attribution, and Footprint (RQ4)}

\begin{figure}[t]
\centering
\includegraphics[width=\columnwidth]{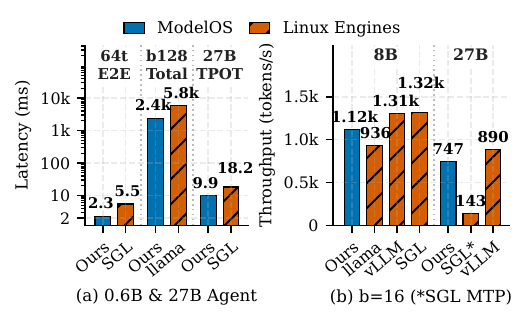}
\caption{Single model efficiency: (a)~0.6B 64 token E2E, 0.6B b=128 total, and 27B 20K agent TPOT (log scale), and (b)~batch 16 throughput on 8B and 27B.}
\label{fig:rq4_tpot}
\end{figure}

\begin{figure}[t]
\centering
\includegraphics[width=\columnwidth]{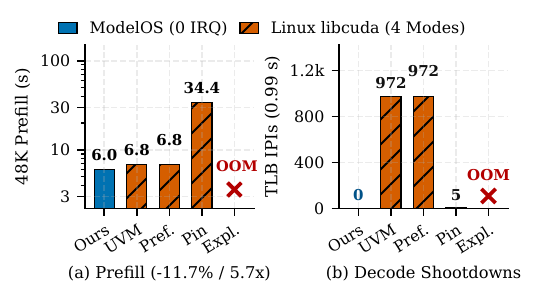}
\caption{Controlled same Model Image 27B Linux driver attribution on a 48,064 token bit identical request across four \texttt{libcuda} modes: (a)~48K prefill latency (log scale) and (b)~decode TLB shootdown IPIs in 0.99~s.}
\label{fig:rq4_same_image}
\end{figure}

\begin{figure}[t]
\centering
\includegraphics[width=\columnwidth]{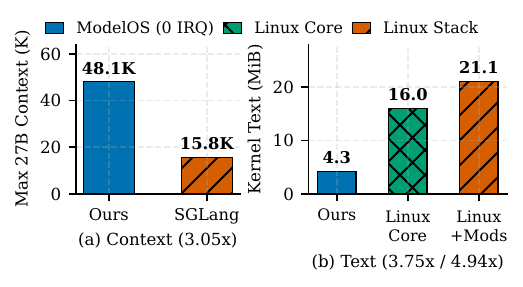}
\caption{Footprint: (a)~max single GPU 27B context (3.05$\times$ vs SGLang) and (b)~kernel text (3.75$\times$ core / 4.94$\times$ stack).}
\label{fig:rq4_footprint}
\end{figure}

Finally, we test whether removing process boundaries preserves steady state single model and MoE efficiency, isolate the exact cost of the Linux driver stack on an identical 27B Model Image, and measure memory footprint and polling cost (RQ4).
Across single model workloads (Figure~\ref{fig:rq4_tpot}), one ring 0 polling core speeds up short 64 token 0.6B E2E requests 2.4$\times$ over SGLang (1.9$\times$ at 512 and 1.5$\times$ at 1,024 tokens) and 128 concurrent 0.6B requests 2.4$\times$ over llama.cpp by removing socket, threading, and driver submission jitter.
On long 20K multi turn agent traces, \sys{} sustains 9.86--9.93~ms 27B decode TPOT (1.85$\times$ faster than SGLang MTP at 18.21~ms).
At compute bound batch 16 (Figure~\ref{fig:rq4_tpot}(b)), \sys{} runs unmodified captured kernels 1.19$\times$ faster than llama.cpp on 8B and 5.24$\times$ faster than SGLang MTP on 27B (whose batch 16 TTFT spikes to 13.5~s), reaching 84--85\% of vLLM/SGLang peak throughput (residual gap from padded static capture shapes) while delivering lower 128 token 27B TTFT (56 vs 80--87~ms).
On Qwen3.8-Flash-Next colocated with 0.6B (Figure~\ref{fig:rq3_moe}), \sys{} beats Linux Strata + vLLM by 1.75$\times$ on Flash decode (118.4 vs 67.5~tokens/s; standalone ShareGPT reaches 133.7~tokens/s / 438.7~ms TTFT), 1.67$\times$ on Flash TTFT, and 7.3$\times$ on 0.6B TTFT.
Although Strata's decode GPU hit rate is slightly higher (95.1\% vs 94.3\%), elastic global VRAM expands Flash's expert pool from 19.4 to 22.6~GiB while single kernel polling removes cross process CPU contention and driver staging on the four core VM.

\paragraph{Same Model Image Linux driver attribution.}
Cross engine benchmarks vary kernels and compilers, so to isolate the Linux OS and \texttt{libcuda} driver layer directly, we execute the identical 27B Model Image, weights, and CUDA kernels on both \sys{} and a four mode Linux \texttt{libcuda.so.1} adapter (explicit \texttt{cuMemAlloc}, UVM, UVM with prefetch, and UVM with host pinned step buffers) over a 48,064 token request producing bit identical token IDs (Figure~\ref{fig:rq4_same_image}).
The Model Image declares a 33.04~GiB virtual device layout (including a 12.45~GiB sparse virtual KV arena), of which 48K execution touches only 548 unique 2~MiB KV pages (1.07~GiB physical KV, 21.66~GiB total VRAM on \sys{}).
Figure~\ref{fig:rq4_same_image} reveals a sharp Linux driver trilemma.
Explicit \texttt{cuMemAlloc} eagerly commits virtual reservations and hits CUDA OOM (11.17~GiB free before the 12.45~GiB KV arena; a fixed 50K explicit cap still takes 29.55~GiB and loses sparse sizing).
NVIDIA UVM avoids OOM, yet slows 48K prefill 11.7\% (6.80 vs 6.00~s), fires 43,215 interrupts, and triggers 972 decode TLB shootdown IPIs in 0.99~s ($\sim$1,000/s vs 0 IRQs and 0 IPIs on \sys{}; \texttt{strace} shows all 1,180 \texttt{ioctl} calls take just 0.24~s or 0.33\% of the 72~s run).
Under live retained graph inference, \texttt{cuMemPrefetchAsync} ($\ge$256~MiB) adds +0.66\% without cutting IPIs, while host pinned step buffers ($<$64~MiB) cut TLB IPIs 99.5\% (972 to 5) at a 5.73$\times$ PCIe prefill cost (34.4~s).
Direct ring 0 2~MiB GPU page tables and replayable page faults break this trilemma completely.

\paragraph{Footprint, polling cost, and limitations.}
\sys{} reclaims over 2.5~GiB of CUDA context and allocator overhead, exposing 31.44 of 32~GiB VRAM (vs $\le$28.85~GiB in vLLM) and expanding single request 27B context 3.05$\times$ over SGLang's preallocated KV pool (48,064 vs 15,760 tokens; multi turn traces fit longer accumulated turns via prefix reuse) in a 4.27~MiB kernel text (3.75--4.94$\times$ smaller than Linux) with 0 interrupts (Figure~\ref{fig:rq4_footprint}).
Four explicit boundaries bound this design:
(1)~zero interrupt polling consumes 1,460.2 host CPU seconds over the 600~s 6M trace (3.95 CPU seconds per 1,000 output tokens);
(2)~subsecond 27B host RAM wake mirrors 19.6~GiB of weights in RAM (falling back to 5.81~s cold NVMe resume when RAM is constrained);
(3)~each GPU board and firmware requires a one time offline boot tape capture, with unrecoverable GPU faults resetting the VM; and
(4)~the current OS targets single GPU hosts, leaving multi GPU NVLink collectives for future work.

\section{Related Work}
\label{sec:related}

\paragraph{Specialized OSes and dataplanes.}
Exokernel~\cite{engler1995exokernel} delegates resource management to untrusted libraries; unikernels~\cite{madhavapeddy2013unikernels,kuenzer2021unikraft,raza2023ukl} specialize application and OS code; Singularity~\cite{hunt2007singularity}, Theseus~\cite{boos2020theseus}, and RedLeaf~\cite{narayanan2020redleaf} use language safety for isolation.
Arrakis~\cite{peter2014arrakis}, IX~\cite{belay2014ix}, Shenango~\cite{ousterhout2019shenango}, Caladan~\cite{fried2020caladan}, Demikernel~\cite{zhang2021demikernel}, and Junction~\cite{fried2024junction} poll I/O queues for microsecond RPCs.
\sys{} owns discrete GPU page tables, copy engines, and model lifecycles in ring 0 (Table~\ref{tab:related_compare}).

\paragraph{GPU OS layers, driver hooks, and GPU memory.}
PTask~\cite{rossbach2011ptask}, GPUfs~\cite{silberstein2013gpufs}, GPUnet~\cite{kim2014gpunet}, LAKE~\cite{fingler2023lake}, Paella~\cite{ng2023paella}, LithOS~\cite{coppock2025lithos}, and XSched~\cite{shen2025xsched} add OS managed GPU graphs, I/O, kernel offloading, and preemptive scheduling, while \texttt{gpu\_ext}~\cite{zheng2025gpuext} attaches extended Berkeley Packet Filter (eBPF) hooks inside Linux's open GPU driver for programmable scheduling and UVM policies.
GMLake~\cite{guo2024gmlake}, vAttention~\cite{prabhu2025vattention}, MoonBright~\cite{zhang2026moonbright}, and PhoenixOS~\cite{wei2025phoenixos} improve allocation or checkpointing within Linux GPU stacks.
GPUReplay~\cite{park2022gpureplay} replays recorded mobile GPU workloads on a minimal stack, including bare metal, without managing global model lifecycles.

\paragraph{LLM serving and programmable engines.}
Clockwork~\cite{gujarati2020clockwork}, Orca~\cite{yu2022orca}, vLLM~\cite{kwon2023vllm}, Sarathi-Serve~\cite{agrawal2024sarathi}, DistServe~\cite{zhong2024distserve}, SGLang~\cite{zheng2024sglang}, and Llumnix~\cite{sun2024llumnix} pioneered predictable multi model serving, continuous batching, paged KV, chunked prefill, disaggregation, prefix caching, and live migration in user space, while ServerlessLLM~\cite{fu2024serverlessllm}, BlitzScale~\cite{zhang2025blitzscale}, kvcached~\cite{kvcached}, Aegaeon~\cite{aegaeon2025}, and Strata~\cite{strata2026} accelerate loading, autoscaling, KV sharing, and MoE offloading on Linux and CUDA.
Symphony~\cite{gim2025symphony} exposes model computation and KV files to inference programs; Pie~\cite{gim2025pie} executes WebAssembly inference programs; Mirage Persistent Kernel (MPK)~\cite{cheng2026mpk} compiles tensor programs into GPU megakernels.

\section{Conclusion}
\label{sec:conclusion}

Dedicated AI hosts run large models as their primary workload, yet conventional stacks trap serving inside process oriented OSes and proprietary libcuda runtimes that split model semantics from hardware control.
We presented \sys{}, a standalone Rust OS that elevates models, typed Model Objects, and Relocatable Canonical Programs to first-class kernel abstractions beneath stateless Step Policies.
By uniting workload semantics with direct ring 0 GPU and I/O control, \sys{} reduces multi gigabyte model switches to millisecond OS transitions, expresses scheduling and tiering as pure decision tables, and delivers nearly full single GPU VRAM with low latency across dense, hybrid, and sparse MoE models.

\clearpage
\bibliographystyle{plain}
\bibliography{refs}

@inproceedings{kwon2023vllm,
  title={Efficient Memory Management for Large Language Model Serving with {PagedAttention}},
  author={Kwon, Woosuk and Li, Zhuohan and Zhuang, Siyuan and Sheng, Ying and Zheng, Lianmin and Yu, Cody Hao and Gonzalez, Joseph E. and Zhang, Hao and Stoica, Ion},
  booktitle={Proceedings of the 29th ACM Symposium on Operating Systems Principles (SOSP)},
  year={2023}
}

@inproceedings{zheng2024sglang,
  title={{SGLang}: Efficient Execution of Structured Language Model Programs},
  author={Zheng, Lianmin and Yin, Liangsheng and Xie, Zhiqiang and Sun, Chuyue and Huang, Jeff and Yu, Cody Hao and Cao, Shiyi and Kozyrakis, Christos and Stoica, Ion and Gonzalez, Joseph E. and Barrett, Clark and Sheng, Ying},
  booktitle={Advances in Neural Information Processing Systems (NeurIPS)},
  year={2024}
}

@inproceedings{fu2024serverlessllm,
  title={{ServerlessLLM}: Low-Latency Serverless Inference for Large Language Models},
  author={Fu, Yao and Xue, Leyang and Huang, Yeqi and Brabete, Andrei-Octavian and Ustiugov, Dmitrii and Patel, Yuvraj and Mai, Luo},
  booktitle={Proceedings of the 18th USENIX Symposium on Operating Systems Design and Implementation (OSDI)},
  year={2024}
}

@inproceedings{yu2022orca,
  title={Orca: A Distributed Serving System for Transformer-Based Generative Models},
  author={Yu, Gyeong-In and Jeong, Joo Seong and Kim, Geon-Woo and Kim, Soojeong and Chun, Byung-Gon},
  booktitle={Proceedings of the 16th USENIX Symposium on Operating Systems Design and Implementation (OSDI)},
  year={2022}
}

@inproceedings{agrawal2024sarathi,
  title={Taming Throughput-Latency Tradeoff in {LLM} Inference with {Sarathi-Serve}},
  author={Agrawal, Amey and Kedia, Nitin and Panwar, Ashish and Mohan, Jayashree and Kwatra, Nipun and Gulavani, Bhargav and Tumanov, Alexey and Ramjee, Ramachandran},
  booktitle={Proceedings of the 18th USENIX Symposium on Operating Systems Design and Implementation (OSDI)},
  year={2024}
}

@inproceedings{zhong2024distserve,
  title={{DistServe}: Disaggregating Prefill and Decoding for Goodput-optimized Large Language Model Serving},
  author={Zhong, Yinmin and Liu, Shengyu and Chen, Junda and Hu, Jianbo and Zhu, Yibo and Liu, Xuanzhe and Jin, Xin and Zhang, Hao},
  booktitle={Proceedings of the 18th USENIX Symposium on Operating Systems Design and Implementation (OSDI)},
  year={2024}
}

@inproceedings{engler1995exokernel,
  title={Exokernel: An Operating System Architecture for Application-Level Resource Management},
  author={Engler, Dawson R. and Kaashoek, M. Frans and O'Toole, Jr., James},
  booktitle={Proceedings of the 15th ACM Symposium on Operating Systems Principles (SOSP)},
  year={1995}
}

@inproceedings{madhavapeddy2013unikernels,
  title={Unikernels: Library Operating Systems for the Cloud},
  author={Madhavapeddy, Anil and Mortier, Richard and Rotsos, Charalampos and Scott, David and Singh, Balraj and Gazagnaire, Thomas and Smith, Steven and Hand, Steven and Crowcroft, Jon},
  booktitle={Proceedings of the 18th ACM International Conference on Architectural Support for Programming Languages and Operating Systems (ASPLOS)},
  year={2013}
}

@inproceedings{raza2023ukl,
  title={Unikernel {Linux} ({UKL})},
  author={Raza, Ali and Unger, Thomas and Boyd, Matthew and Munson, Eric B. and Sohal, Parul and Drepper, Ulrich and Jones, Richard and Bristot de Oliveira, Daniel and Woodman, Larry and Mancuso, Renato and Appavoo, Jonathan and Krieger, Orran},
  booktitle={Proceedings of the 18th European Conference on Computer Systems (EuroSys)},
  year={2023}
}

@inproceedings{peter2014arrakis,
  title={Arrakis: The Operating System is the Control Plane},
  author={Peter, Simon and Li, Jialin and Zhang, Irene and Ports, Dan R. K. and Woos, Doug and Krishnamurthy, Arvind and Anderson, Thomas and Roscoe, Timothy},
  booktitle={Proceedings of the 11th USENIX Symposium on Operating Systems Design and Implementation (OSDI)},
  year={2014}
}

@inproceedings{belay2014ix,
  title={{IX}: A Protected Dataplane Operating System for High Throughput and Low Latency},
  author={Belay, Adam and Prekas, George and Klimovic, Ana and Grossman, Samuel and Kozyrakis, Christos and Bugnion, Edouard},
  booktitle={Proceedings of the 11th USENIX Symposium on Operating Systems Design and Implementation (OSDI)},
  year={2014}
}

@inproceedings{zhang2021demikernel,
  title={The {Demikernel} Datapath {OS} Architecture for Microsecond-Scale Datacenter Systems},
  author={Zhang, Irene and Raybuck, Amanda and Patel, Pratyush and Olynyk, Kirk and Nelson, Jacob and Navarro Leija, Omar S. and Martinez, Ashlie and Liu, Jing and Simpson, Anna Kornfeld and Jayakar, Sujay and Penna, Pedro Henrique and Demoulin, Max and Choudhury, Piali and Badam, Anirudh},
  booktitle={Proceedings of the 28th ACM Symposium on Operating Systems Principles (SOSP)},
  year={2021}
}

@inproceedings{ousterhout2019shenango,
  title={Shenango: Achieving High {CPU} Efficiency for Latency-sensitive Datacenter Workloads},
  author={Ousterhout, Amy and Fried, Joshua and Behrens, Jonathan and Belay, Adam and Balakrishnan, Hari},
  booktitle={Proceedings of the 16th USENIX Symposium on Networked Systems Design and Implementation (NSDI)},
  year={2019}
}

@inproceedings{fried2020caladan,
  title={Caladan: Mitigating Interference at Microsecond Timescales},
  author={Fried, Joshua and Ruan, Zhenyuan and Ousterhout, Amy and Belay, Adam},
  booktitle={Proceedings of the 14th USENIX Symposium on Operating Systems Design and Implementation (OSDI)},
  year={2020}
}

@misc{llamacpp,
  title={{llama.cpp}: {LLM} Inference in {C/C++}},
  author={Gerganov, Georgi and {llama.cpp Contributors}},
  howpublished={\url{https://github.com/ggml-org/llama.cpp}},
  year={2026}
}

@misc{criu,
  title={{CRIU}: Checkpoint/Restore In Userspace},
  author={{CRIU Contributors}},
  howpublished={\url{https://criu.org}},
  year={2026}
}

@inproceedings{kvcached,
  title={Prism: Cost-Efficient Multi-{LLM} Serving via {GPU} Memory Ballooning},
  author={Yu, Shan and Qiao, Yifan and Ma, Mingyuan and Li, Yangmin and Yang, Shuo and Tong, Xinyuan and Wang, Yang and Xie, Zhiqiang and An, Yuwei and Cao, Shiyi and Bao, Ke and Vij, Deepak and Ding, Xiaoning and Wang, Yichen and Lu, Qingda and Wang, Zhong and Gao, Gao and Xu, Harry and Shu, Junyi and Xing, Jiarong and Sheng, Ying},
  booktitle={Proceedings of the 20th USENIX Symposium on Operating Systems Design and Implementation (OSDI)},
  year={2026}
}

@misc{strata2026,
  title={Strata: Local {MoE} Inference Engine},
  author={{Strata Contributors}},
  howpublished={\url{https://github.com/Niko1221/Strata}},
  year={2026}
}

@inproceedings{aegaeon2025,
  title={Aegaeon: Effective {GPU} Pooling for Concurrent {LLM} Serving on the Market},
  author={Xiang, Yuxing and Li, Xue and Qian, Kun and Yang, Yufan and Zhu, Diwen and Yu, Wenyuan and Zhai, Ennan and Liu, Xuanzhe and Jin, Xin and Zhou, Jingren},
  booktitle={Proceedings of the 31st ACM Symposium on Operating Systems Principles (SOSP)},
  year={2025}
}

@inproceedings{reddi2020mlperf,
  title={{MLPerf} Inference Benchmark},
  author={Reddi, Vijay Janapa and Cheng, Christine and Kanter, David and Mattson, Peter and Schmuelling, Guenther and Wu, Carole-Jean and others},
  booktitle={Proceedings of the 47th Annual International Symposium on Computer Architecture (ISCA)},
  year={2020}
}

@inproceedings{boos2020theseus,
  title={Theseus: An Experiment in Operating System Structure and State Management},
  author={Boos, Kevin and Liyanage, Namitha and Ijaz, Ramla and Zhong, Lin},
  booktitle={Proceedings of the 14th USENIX Symposium on Operating Systems Design and Implementation (OSDI)},
  year={2020}
}

@inproceedings{narayanan2020redleaf,
  title={{RedLeaf}: Isolation and Communication in a Safe Operating System},
  author={Narayanan, Vikram and Huang, Tianjiao and Detweiler, David and Appel, Dan and Li, Zhaofeng and Zellweger, Gerd and Burtsev, Anton},
  booktitle={Proceedings of the 14th USENIX Symposium on Operating Systems Design and Implementation (OSDI)},
  year={2020}
}

@inproceedings{rossbach2011ptask,
  title={{PTask}: Operating System Abstractions to Manage {GPUs} as Compute Devices},
  author={Rossbach, Christopher J. and Currey, Jon and Silberstein, Mark and Ray, Baishakhi and Witchel, Emmett},
  booktitle={Proceedings of the 23rd ACM Symposium on Operating Systems Principles (SOSP)},
  year={2011}
}

@inproceedings{ng2023paella,
  title={Paella: Low-Latency Model Serving with Software-Defined {GPU} Scheduling},
  author={Ng, Kelvin K. W. and Demoulin, Henri Maxime and Liu, Vincent},
  booktitle={Proceedings of the 29th ACM Symposium on Operating Systems Principles (SOSP)},
  year={2023}
}

@inproceedings{coppock2025lithos,
  title={{LithOS}: An Operating System for Efficient Machine Learning on {GPUs}},
  author={Coppock, Patrick H. and Zhang, Brian and Solomon, Eliot H. and Kypriotis, Vasileios and Yang, Leon and Sharma, Bikash and Schatzberg, Dan and Mowry, Todd C. and Skarlatos, Dimitrios},
  booktitle={Proceedings of the 31st ACM Symposium on Operating Systems Principles (SOSP)},
  year={2025}
}

@inproceedings{shen2025xsched,
  title={{XSched}: Preemptive Scheduling for Diverse {XPUs}},
  author={Shen, Weihang and Han, Mingcong and Liu, Jialong and Chen, Rong and Chen, Haibo},
  booktitle={Proceedings of the 19th USENIX Symposium on Operating Systems Design and Implementation (OSDI)},
  year={2025}
}

@article{zheng2025gpuext,
  title={{gpu\_ext}: Extensible {OS} Policies for {GPUs} via {eBPF}},
  author={Zheng, Yusheng and Yu, Tong and Yang, Yiwei and Jiang, Minghui and Gao, Xiangyu and Su, Jianchang and Hu, Yanpeng and Mao, Wenan and Zhang, Wei and Williams, Dan and Quinn, Andi},
  journal={arXiv preprint arXiv:2512.12615},
  year={2025}
}

@inproceedings{prabhu2025vattention,
  title={{vAttention}: Dynamic Memory Management for Serving {LLMs} without {PagedAttention}},
  author={Prabhu, Ramya and Nayak, Ajay and Mohan, Jayashree and Ramjee, Ramachandran and Panwar, Ashish},
  booktitle={Proceedings of the 30th ACM International Conference on Architectural Support for Programming Languages and Operating Systems (ASPLOS)},
  year={2025}
}

@inproceedings{zhang2026moonbright,
  title={{MoonBright}: A {GPU} Memory Allocator with Device-Side Page Table Materialization and Deferred {TLB} Coherence},
  author={Zhang, Yangyu and Chen, Lei and Xia, Chunwei and Li, Shuaijiang and Zhang, Shuoming and Li, Zhicheng and Sun, Qianqi and Xiao, Jiawei and Xu, Ruiyuan and Chen, Ao and Li, Guangli and Feng, Xiaobing and Cui, Huimin and Wang, Chenxi and Zhao, Jiacheng},
  booktitle={Proceedings of the 20th USENIX Symposium on Operating Systems Design and Implementation (OSDI)},
  year={2026}
}

@inproceedings{wei2025phoenixos,
  title={{PhoenixOS}: Concurrent {OS}-Level {GPU} Checkpoint and Restore with Validated Speculation},
  author={Wei, Xingda and Huang, Zhuobin and Sun, Tianle and Hao, Yingyi and Chen, Rong and Han, Mingcong and Gu, Jinyu and Chen, Haibo},
  booktitle={Proceedings of the 31st ACM Symposium on Operating Systems Principles (SOSP)},
  year={2025}
}

@inproceedings{park2022gpureplay,
  title={{GPUReplay}: A 50-{KB} {GPU} Stack for Client {ML}},
  author={Park, Heejin and Lin, Felix Xiaozhu},
  booktitle={Proceedings of the 27th ACM International Conference on Architectural Support for Programming Languages and Operating Systems (ASPLOS)},
  year={2022}
}

@inproceedings{kuenzer2021unikraft,
  title={{Unikraft}: Fast, Specialized Unikernels the Easy Way},
  author={Kuenzer, Simon and B{\u{a}}doiu, Vlad-Andrei and Lefeuvre, Hugo and Santhanam, Sharan and Jung, Alexander and Gain, Gaulthier and Soldani, Cyril and Lupu, Costin and Teodorescu, {\c{S}}tefan and R{\u{a}}ducanu, Costi and Banu, Cristian and Mathy, Laurent and Deaconescu, R{\u{a}}zvan and Raiciu, Costin and Huici, Felipe},
  booktitle={Proceedings of the 16th European Conference on Computer Systems (EuroSys)},
  year={2021}
}

@article{hunt2007singularity,
  title={{Singularity}: Rethinking the Software Stack},
  author={Hunt, Galen C. and Larus, James R.},
  journal={ACM SIGOPS Operating Systems Review},
  volume={41},
  number={2},
  pages={37--49},
  year={2007}
}

@inproceedings{fried2024junction,
  title={Making Kernel Bypass Practical for the Cloud with {Junction}},
  author={Fried, Joshua and Chaudhry, Gohar Irfan and Saurez, Enrique and Choukse, Esha and Goiri, {\'I}{\~n}igo and Elnikety, Sameh and Fonseca, Rodrigo and Belay, Adam},
  booktitle={Proceedings of the 21st USENIX Symposium on Networked Systems Design and Implementation (NSDI)},
  year={2024}
}

@inproceedings{silberstein2013gpufs,
  title={{GPUfs}: Integrating a File System with {GPUs}},
  author={Silberstein, Mark and Ford, Bryan and Keidar, Idit and Witchel, Emmett},
  booktitle={Proceedings of the 18th ACM International Conference on Architectural Support for Programming Languages and Operating Systems (ASPLOS)},
  year={2013}
}

@inproceedings{kim2014gpunet,
  title={{GPUnet}: Networking Abstractions for {GPU} Programs},
  author={Kim, Sangman and Huh, Seonggu and Zhang, Xinya and Hu, Yige and Wated, Amir and Witchel, Emmett and Silberstein, Mark},
  booktitle={Proceedings of the 11th USENIX Symposium on Operating Systems Design and Implementation (OSDI)},
  year={2014}
}

@inproceedings{fingler2023lake,
  title={Towards a Machine Learning-Assisted Kernel with {LAKE}},
  author={Fingler, Henrique and Tarte, Isha and Yu, Hangchen and Szekely, Ariel and Hu, Bodun and Akella, Aditya and Rossbach, Christopher J.},
  booktitle={Proceedings of the 28th ACM International Conference on Architectural Support for Programming Languages and Operating Systems (ASPLOS)},
  year={2023}
}

@inproceedings{guo2024gmlake,
  title={{GMLake}: Efficient and Transparent {GPU} Memory Defragmentation for Large-Scale {DNN} Training with Virtual Memory Stitching},
  author={Guo, Cong and Zhang, Rui and Xu, Jiale and Leng, Jingwen and Liu, Zihan and Huang, Ziyu and Guo, Minyi and Wu, Hao and Zhao, Shouren and Zhao, Junping and Zhang, Ke},
  booktitle={Proceedings of the 29th ACM International Conference on Architectural Support for Programming Languages and Operating Systems (ASPLOS)},
  year={2024}
}

@inproceedings{cheng2026mpk,
  title={{MPK}: A Compiler and Runtime for Mega-Kernelizing Tensor Programs},
  author={Cheng, Xinhao and Zhang, Zhihao and Zhou, Yu and Ji, Jianan and Jiang, Jinchen and Zhao, Zepeng and Xiao, Ziruo and Ye, Zihao and Huang, Yingyi and Lai, Ruihang and Jin, Hongyi and Hou, Bohan and Wu, Mengdi and Dong, Yixin and Yip, Anthony and Wang, Songting and Yang, Wenqin and Miao, Xupeng and Chen, Tianqi and Jia, Zhihao},
  booktitle={Proceedings of the 20th USENIX Symposium on Operating Systems Design and Implementation (OSDI)},
  year={2026}
}

@inproceedings{gujarati2020clockwork,
  title={Serving {DNNs} like {Clockwork}: Performance Predictability from the Bottom Up},
  author={Gujarati, Arpan and Karimi, Reza and Alzayat, Safya and Hao, Wei and Kaufmann, Antoine and Vigfusson, Ymir and Mace, Jonathan},
  booktitle={Proceedings of the 14th USENIX Symposium on Operating Systems Design and Implementation (OSDI)},
  year={2020}
}

@inproceedings{sun2024llumnix,
  title={{Llumnix}: Dynamic Scheduling for Large Language Model Serving},
  author={Sun, Biao and Huang, Ziming and Zhao, Hanyu and Xiao, Wencong and Zhang, Xinyi and Li, Yong and Lin, Wei},
  booktitle={Proceedings of the 18th USENIX Symposium on Operating Systems Design and Implementation (OSDI)},
  year={2024}
}

@inproceedings{zhang2025blitzscale,
  title={{BlitzScale}: Fast and Live Large Model Autoscaling with {$O(1)$} Host Caching},
  author={Zhang, Dingyan and Wang, Haotian and Liu, Yang and Wei, Xingda and Shan, Yizhou and Chen, Rong and Chen, Haibo},
  booktitle={Proceedings of the 19th USENIX Symposium on Operating Systems Design and Implementation (OSDI)},
  year={2025}
}

@inproceedings{gim2025symphony,
  title={Serve Programs, Not Prompts},
  author={Gim, In and Zhong, Lin},
  booktitle={Proceedings of the 20th Workshop on Hot Topics in Operating Systems (HotOS)},
  year={2025}
}

@inproceedings{gim2025pie,
  title={{Pie}: A Programmable Serving System for Emerging {LLM} Applications},
  author={Gim, In and Ma, Zhiyao and Lee, Seung-seob and Zhong, Lin},
  booktitle={Proceedings of the 31st ACM Symposium on Operating Systems Principles (SOSP)},
  year={2025}
}

@inproceedings{yang2025gateddeltanet,
  title={Gated Delta Networks: Improving {Mamba2} with Delta Rule},
  author={Yang, Songlin and Kautz, Jan and Hatamizadeh, Ali},
  booktitle={Proceedings of the 13th International Conference on Learning Representations (ICLR)},
  year={2025}
}

@article{yang2025qwen3,
  title={{Qwen3} Technical Report},
  author={Yang, An and Li, Anfeng and Yang, Baosong and Zhang, Beichen and Hui, Binyuan and Zheng, Bo and others},
  journal={arXiv preprint arXiv:2505.09388},
  year={2025}
}

@article{zhao2025qwen3guard,
  title={{Qwen3Guard} Technical Report},
  author={Zhao, Haiquan and Yuan, Chenhan and Huang, Fei and Hu, Xiaomeng and Zhang, Yichang and Yang, An and Yu, Bowen and Liu, Dayiheng and Zhou, Jingren and Lin, Junyang and others},
  journal={arXiv preprint arXiv:2510.14276},
  year={2025}
}

@misc{qwen2026qwen35,
  title={{Qwen3.5}: Towards Native Multimodal Agents},
  author={{Qwen Team}},
  howpublished={\url{https://qwen.ai/blog?id=qwen3.5}},
  year={2026}
}

@misc{qwen2026qwen38flash,
  title={{Qwen3.8-Flash-Next}: A New Architecture, Towards Ultimate Cost-Efficiency},
  author={{Qwen Team}},
  howpublished={\url{https://qwen.ai/blog?id=qwen3.8-flash-next}},
  year={2026}
}

@inproceedings{gloeckle2024mtp,
  title={Better \& Faster Large Language Models via Multi-Token Prediction},
  author={Gloeckle, Fabian and Youbi Idrissi, Badr and Rozi{\`e}re, Baptiste and Lopez-Paz, David and Synnaeve, Gabriel},
  booktitle={Proceedings of the 41st International Conference on Machine Learning (ICML)},
  year={2024}
}

@inproceedings{zhang2021harvested,
  title={Faster and Cheaper Serverless Computing on Harvested Resources},
  author={Zhang, Yanqi and Goiri, {\'I}{\~n}igo and Chaudhry, Gohar Irfan and Fonseca, Rodrigo and Elnikety, Sameh and Delimitrou, Christina and Bianchini, Ricardo},
  booktitle={Proceedings of the 28th ACM Symposium on Operating Systems Principles (SOSP)},
  year={2021}
}

@misc{mlperf2025llama31,
  title={{MLPerf} Inference 5.1: Benchmarking Small {LLMs} with {Llama3.1-8B}},
  author={Iyengar, Taran and Atta-Fosu, Thomas and Kong, Zihao},
  howpublished={MLCommons, \url{https://mlcommons.org/2025/09/small-llm-inference-5-1/}},
  year={2025}
}

@inproceedings{yang2025swesmith,
  title={{SWE-smith}: Scaling Data for Software Engineering Agents},
  author={Yang, John and Lieret, Kilian and Jimenez, Carlos E. and Wettig, Alexander and Khandpur, Kabir and Zhang, Yanzhe and Hui, Binyuan and Press, Ofir and Schmidt, Ludwig and Yang, Diyi},
  booktitle={Advances in Neural Information Processing Systems (NeurIPS)},
  year={2025}
}

@misc{sharegpt,
  title={{ShareGPT} Dataset},
  author={{ShareGPT}},
  howpublished={\url{https://sharegpt.com/}},
  year={2023}
}
\end{document}